\documentclass[reqno]{amsart}
\usepackage[a4paper,margin=2.5cm,includefoot]{geometry}
\usepackage{fancyhdr}

\usepackage[titletoc,title]{appendix}

\usepackage[bb=libus]{mathalpha}
\usepackage{geometry}
\usepackage{yfonts}
\usepackage[T1]{fontenc} 
\usepackage[utf8]{inputenc} 
\usepackage{mathtools}
\usepackage{amssymb}
\usepackage{amsthm}
\usepackage{bbm}
\usepackage{mathrsfs}
\usepackage[english]{babel} 
\usepackage{enumitem}
\usepackage{dsfont}
\usepackage{url}
\usepackage{graphicx}
\usepackage{braket}
\usepackage{nicematrix}
\usepackage{cancel}

\usepackage{hyperref}
\hypersetup{linktocpage=true, colorlinks=true, breaklinks=true, linkcolor=blue, menucolor=black, urlcolor=black,citecolor=blue,filecolor=green}

\newcommand{\N}{\mathbb{N}} 
\newcommand{\R}{\mathbb{R}} 
\newcommand{\C}{\mathbb{C}} 
\DeclareMathOperator{\id}{Id}
\newcommand{\1}{\mathds{1}}

\numberwithin{equation}{section}

\theoremstyle{plain}

\newtheorem{prop}{Proposition}[section]
\newtheorem{thrm}[prop]{Theorem}
\newtheorem{cor}[prop]{Corollary}
\newtheorem{lemma}[prop]{Lemma}

\theoremstyle{definition}

\newtheorem{assumption}{Assumption}

\newtheorem{assumptionalt}{Assumption}[assumption]

\newenvironment{assumptionp}[1]{
	\renewcommand\theassumptionalt{#1}
	\assumptionalt
}{\endassumptionalt}

\newcommand{\hatQ}{\widehat{\mathbf{Q}}_{\alpha,T}}
\newcommand{\hatEQ}{\widehat{\mathbf{E}}_{\alpha,T}}
\newcommand{\Qplus}{\mathbf{Q}_{\alpha,T}^{+}}
\newcommand{\Qminus}{\mathbf{Q}_{\alpha,T}^{-}}
\newcommand{\hatP}{\widehat{\mathbb{P}}_{\alpha,T}}
\newcommand{\hatE}{\widehat{\mathbb{E}}_{\alpha,T}}

\newcommand{\Nfinite}{\mathbf N_{\operatorname{f}}(\mathcal I)}

\begin{document}

\author{Steffen Polzer}
\address{Steffen Polzer \hfill\newline
	\indent Institute of Science and Technology Austria, Am Campus 1, Klosterneuburg, 3400, Austria
}
\email{steffen.polzer@ist.ac.at}

\title{Stochastic ordering in regular polaron models}

\begin{abstract} 
	\noindent
		For a class of polaron-type models with regular particle-field interaction, we derive the strong-coupling asymptotics of the vacuum overlap and expected boson number of the ground state at total momentum zero. We show linear divergence of the effective mass as a function of the coupling parameter and prove that the rate of divergence does not exceed the Pekar mass.
		For our proofs, we develop a framework that allows us to compare ground state properties of the polaron with those of suitable van Hove Hamiltonians by comparing associated point processes in the sense of stochastic order.  
		For a class of non-regular models, we show the absence of ground states at every fixed total momentum, in particular yielding a new proof of the absence of ground states of the fibers of the UV-regularized massless Nelson model.
\end{abstract}

\maketitle	

\setcounter{tocdepth}{1}

\section{Introduction and main results}
\label{Section: Introduction}
\setcounter{tocdepth}{1}
The polaron describes the interaction of a charged particle with a bosonic field. For suitable functions $\omega$ and $v$ on $\R^d$, called the dispersion relation and the form factor, the Hamiltonian $H_\alpha(P)$ at fixed total momentum $P\in \R^d$ and coupling $\alpha>0$ is the self-adjoint operator on bosonic Fock space 
$\mathcal F(L^2(\R^d))$ 
over $L^2(\R^d)$ formally given by
\begin{equation}
	\label{Equation: Hamiltonianof polaron at fixed total momentum}
	H_\alpha(P) = \frac{1}{2} |P - P_{\mathrm f}|^2 + \mathrm d\Gamma(\omega) + \sqrt{\alpha}\varphi(v)
\end{equation}
where $P_{\mathrm f} = \mathrm d\Gamma(\operatorname{id}_{\R^d})$ and $\mathrm d\Gamma(\omega)$ are field momentum and energy, respectively (with $\operatorname{id}_{\R^d}$ and $\omega$ acting as multiplication operators) and $\varphi(v) = a^*(v) + a(v)$ is the Segal field operator, with $a^*(v)$ and $a(v)$ being the creation and annihilation operators associated to $v$. In this article, we will primarily be interested in {\em regular} polaron-type models, for which 
\begin{equation}
	\label{Equation: Assumption regularity}
	\int_{\R^d}(1+ |k|^2) |v(k)|^2 \, \mathrm dk < \infty, \quad \int_{\R^d} \frac{|v(k)|^2}{\omega(k)} \, \mathrm dk< \infty, \quad \int_{\R^d} \frac{|v(k)|^2}{\omega(k)^2} \, \mathrm dk< \infty, \tag{REG}
\end{equation}
hold. 
At strong coupling, the interaction with the field tightly localizes the particle and the ground state energy $E_\alpha \coloneqq E_\alpha(0) \coloneqq \inf \sigma(H_\alpha(0))$ coincides in leading order with the ground state energy $E^+_\alpha = -\alpha \|v/\sqrt{\omega}\|_{L^2}^2$ of the (explicitly diagonalizable) van Hove Hamiltonian
\begin{equation*}
	H_{\alpha}^{+} \coloneqq \mathrm d \Gamma(\omega) + \sqrt{\alpha} \varphi(v)
\end{equation*}
describing the interaction between a classical point charge and a bosonic field, i.e.\
\begin{equation}
	\label{Equation: Strong coupling limit of GSE}
	\lim_{\alpha \to \infty} \frac{E_\alpha}{\alpha} = - \|v/\sqrt{\omega}\|_{L^2}^2,
\end{equation}
holds, see \cite{MS22} where also the first-order correction is given under their regularity assumptions. In the following, we will develop a framework which allows us to compare additional ground state properties of $H_\alpha(0) $ and $H_\alpha^+$ at strong coupling by comparing associated point processes in the sense of stochastic order. This not only gives an additional proof of \eqref{Equation: Strong coupling limit of GSE}, but also allows us to derive the strong-coupling asymptotics of the vacuum overlap and the expected boson number of the ground state as well as to partially prove the conjectured strong-coupling asymptotics of the effective mass.

To state our precise assumptions on $v$ and $\omega$, we recall that a function $f \in C^\infty(0, \infty)$ is called completely monotone if $(-1)^n f^{(n)}(t) \geq 0$ for all $t> 0$ and $n\in \N$. By Bernstein's theorem, a function $f$ is completely monotone if and only if it is the Laplace transform of a measure on $[0, \infty)$, see e.g.\ \cite{Donoghue.1974}. A non-negative function $f \in C^\infty(0, \infty)$ is called a Bernstein function if $f'$ is completely monotone. Notice that Bernstein functions are in particular non-decreasing. We will make the following standing assumption.

\begin{assumptionp}{CM}
	\label{Assumption: Assumption 1}
	The functions $\omega$ and $v$ are radially symmetric. The function $|k|^2 \mapsto |v(k)|^2$ is completely monotone with $v \not \equiv 0$ and $\lim_{|k|\to \infty} v(k) = 0$. The function $|k|^2 \mapsto  \omega(k)$ is strictly positive on $(0, \infty)$ and a Bernstein function.
\end{assumptionp}

In the ground state $\phi_\alpha^+$ of $H_\alpha^+$, the boson number $\mathbf N = \mathrm d \Gamma(1)$ is Poisson distributed with intensity $\alpha \|v/\omega\|_{L^2}^2$. In particular,
\begin{equation}
	\label{Equation: Vacuum overlap and expected boson number for VH Hamiltonian}
	\langle \phi_\alpha^+, \mathbf N \phi_\alpha^+ \rangle = -\log \big(|\langle \Omega, \phi_\alpha^+ \rangle|^2\big) = \alpha \|v/\omega\|_{L^2}^2
\end{equation}
where $\Omega$ denotes the Fock vacuum. As we will see in Corollary \ref{Corollary: GS for regular Hamiltonian at zero momentum} below, under Assumptions \eqref{Assumption: Assumption 1} and \eqref{Equation: Assumption regularity}, $H_\alpha(0)$ has a ground state $\phi_\alpha$. It is well known that this implies that $\phi_\alpha$ is unique (up to a phase) and non-orthogonal to $\Omega$, see \cite{Miyao.2010} for a proof for the Fröhlich polaron that generalizes to our setup. 
Our first two results, which will be proven in Sections \ref{Section: Strong coupling asymptotics of the vacuum overlap} and \ref{Section: Strong coupling asymptotics of the expected boson number}, respectively, show that \eqref{Equation: Vacuum overlap and expected boson number for VH Hamiltonian} remains true in leading order for $\phi_\alpha$ as $\alpha \to \infty$.
\begin{thrm}
	\label{Theorem: strong-coupling asymptotics of vacuum overlap}
	Assume that \eqref{Assumption: Assumption 1} and \eqref{Equation: Assumption regularity} hold. Then 
	\begin{equation*}
		\lim_{\alpha \to \infty} \frac{-\log\big( |\langle \Omega, \phi_\alpha \rangle|^2\big)}{\alpha} =  \|v/\omega\|_{L^2}^2.
	\end{equation*}
\end{thrm}

\begin{thrm}
	\label{Theorem: strong-coupling asymptotics expected boson number}
	Assume that \eqref{Assumption: Assumption 1} and \eqref{Equation: Assumption regularity} hold and that $\omega$ is massive, i.e.\ that $\inf_k \omega(k)>0$. Then
	\begin{equation*}
		\lim_{\alpha \to \infty}  \frac{\langle \phi_\alpha, \mathbf N \phi_\alpha \rangle}{\alpha} =  \|v/\omega\|_{L^2}^2.
	\end{equation*}
\end{thrm}

We point out that the statement of Theorem \ref{Theorem: strong-coupling asymptotics expected boson number} is likely accessible using the ground state estimates given in \cite{MS22} as replacing $\omega$ by $\omega + \varepsilon$ perturbs the Hamiltonian $H_\alpha(0)$ by $\varepsilon \mathbf N$.

Our next result concerns the effective mass $m_{\operatorname{eff}}(\alpha)$, which is defined as the inverse curvature of the energy-momentum relation $P \mapsto E_\alpha(P) \coloneqq \inf \sigma(H_\alpha(P))$ at the origin, i.e.
\begin{equation}
	\label{Equation: Defintion effective mass}
	m_{\operatorname{eff}}(\alpha) \coloneqq \bigg( 2\lim_{|P| \downarrow 0}\frac{E_\alpha(P) - E_\alpha(0)}{|P|^2} \bigg)^{-1}.
\end{equation}
For the Fröhlich model of the polaron (for which \eqref{Equation: Assumption regularity} is not satisfied), the Landau--Pekar formula, which gives the strong-coupling asymptotics of $m_{\operatorname{eff}}(\alpha)$, has recently been proven by Brooks and Seiringer \cite{Brooks.Seiringer2024} and Brooks \cite{Brooks.2026}, where the optimal upper and lower bounds on the rate of growth of the effective mass were given, respectively. See also \cite{BetzPolzer.2023, Se24a, BazaesMukherjeeSellkeVaradhan.2026} where lower bounds on the effective mass in the Fröhlich model were obtained with probabilistic methods.
For the regular polaron models considered here, it was conjectured in \cite{MS22} that
\begin{equation}
	\label{Equation: Landau-Pekhar conjecture}
	\lim_{\alpha \to \infty} \frac{ m_{\operatorname{eff}}(\alpha)}{\alpha} = M_{\operatorname{Pek}} \coloneqq \frac{2}{d} \int_{\R^d} \frac{|v(k)|^2}{\omega(k)^{3}} |k|^2 \mathrm dk.
\end{equation}
The authors additionally showed (under their assumptions) that $m_{\operatorname{eff}}(\alpha)$ diverges at least as fast as $c\alpha^{1/4}$ as $\alpha \to \infty$. We point out that the upper bound on the mean square displacement for polaron path measures with regular interaction given in \cite{BetzSchmidtSellke.2025a} can, under our assumptions, be applied to show that the effective mass diverges at least as fast as $c\alpha/\log(\alpha)^3$, see the proof of Proposition \ref{Propostion: Upper bound on expected value of sigmast} below. 
Our next result improves this to linear divergence and additionally shows that the rate of growth does not exceed $M_{\operatorname{Pek}}$.

\begin{thrm}
	\label{Theorem: strong-coupling asymptotics of effective mass}
	Assume that \eqref{Assumption: Assumption 1} and \eqref{Equation: Assumption regularity} hold and that $\omega$ is massive. Then there exists some $c>0$ such that for all $\alpha>0$
	\begin{equation*}
	 	1+ c\alpha \leq m_{\operatorname{eff}}(\alpha) \leq 1+ \alpha M_{\operatorname{Pek}}.
	\end{equation*}
\end{thrm}
We will show Theorem \ref{Theorem: strong-coupling asymptotics of effective mass} in Section \ref{Section: Bounds on the effective mass} below, see Propositions \ref{Proposition: Upper bound on effective mass} and \ref{Proposition: Lower bound on effective mass}.

Let us now mention the implications of our results for non-regular polaron models, for which \eqref{Equation: Assumption regularity} does not hold. Assuming that \eqref{Assumption: Assumption 1} and
\begin{equation}
	\label{Equation: integrability Assumption}
	\int_{\R^d} \frac{|v(k)|^2}{1+|k|^2} \frac{1+\omega(k)}{\omega(k)} \, \mathrm dk < \infty \tag{INT}
\end{equation}
hold, the field operator $\varphi(v)$ is infinitesimally form-bounded with respect to $\frac12 |P - P_f|^2 + \mathrm d\Gamma(\omega)$ and \eqref{Equation: Hamiltonianof polaron at fixed total momentum} defines a self-adjoint operator via its quadratic form, see \cite{LY58, DesioSeiringer.2025}. 
Assumptions \eqref{Assumption: Assumption 1} and \eqref{Equation: integrability Assumption} are in particular satisfied for the Fröhlich polaron, for which $d = 3$, $\omega(k) = 1$ and $v(k) = \sqrt{1/(2\pi^2)} |k|^{-1}$ and for the Nelson model with a Gaussian ultraviolet regularization,  for which $d=3$, $\omega(k) = \sqrt{|k|^2 + m^2}$ and $v(k) =  e^{-\varepsilon |k|^2} \omega(k)^{-1/2}$ for some $\varepsilon>0, m\geq 0$. Under \eqref{Assumption: Assumption 1} and \eqref{Equation: integrability Assumption}, the limit in \eqref{Equation: Defintion effective mass} exists by concavity of $|P|^2 \mapsto E_\alpha(P)$ and lies in $[0, 1/2]$ \cite{DesioSeiringer.2025, Pol26}. Hence, $m_{\operatorname{eff}}$ is well defined, with the convention $0^{-1}\coloneqq \infty$. 
By showing monotonicity properties of the ground state energy, vacuum overlap, expected boson number and effective mass in a suitably chosen regularization parameter, we will derive the following strong-coupling estimates which will be proved in Section \ref{Section: Implications to non-regular polaron models}. 
\begin{thrm}
	\label{Theorem: non regular polaron models}
	Assume that \eqref{Assumption: Assumption 1} and \eqref{Equation: integrability Assumption} hold. Then the following statements hold regardless of whether $\|v/\omega \|_{L^2}^2$ and $\|v/\sqrt{\omega} \|_{L^2}^2$ are finite or infinite.
	\begin{enumerate}
		\item We have
			\begin{equation*}
			\limsup_{\alpha \to \infty} \frac{E_\alpha}{\alpha} \leq - \|v/\sqrt{\omega} \|_{L^2}^2, \quad \quad \liminf_{\alpha \to \infty}  \frac{m_{\operatorname{eff}}(\alpha)}{\alpha} > 0.
		\end{equation*}
		\item If we additionally assume that $H_\alpha(0)$ has for every $\alpha>0$ a ground state $\phi_\alpha$ then
		\begin{equation*}
			\liminf_{\alpha \to \infty} \frac{-\log\big( |\langle \Omega, \phi_\alpha \rangle|^2\big)}{\alpha} \geq \|v/\omega \|_{L^2}^2.
		\end{equation*}
		\item If $\omega$ is massive then\footnote{$\langle \phi_\alpha, \mathbf N \phi_\alpha \rangle$ should here be understood in the quadratic form sense.}
		\begin{equation*}
			\liminf_{\alpha \to \infty}  \frac{\langle \phi_\alpha, \mathbf N \phi_\alpha \rangle}{\alpha} \geq \|v/\omega \|_{L^2}^2.
		\end{equation*}
	\end{enumerate}
\end{thrm}

Our last result, which will be proven in Section \ref{Section: Absence of GS} below, is a criterion for the absence of ground states and in particular gives a new proof of the absence of ground states of the fibers in the suitably UV-regularized massless Nelson model \cite{Dam.2020}, see also \cite{Dam.Hinrichs.2022} for a proof of the absence in the renormalized model.

\begin{thrm}
	\label{Theorem: Criterion for absence of ground states}
	Assume \eqref{Assumption: Assumption 1} and \eqref{Equation: integrability Assumption} hold. If
	\begin{equation*}
		\int_{\R^d} \frac{|v(k)|^2}{(\omega(k) + |k|^2)^{2}} \, \mathrm dk = \infty
	\end{equation*}
	then $H_\alpha(P)$ does not have a ground state for any $P\in \R^d$.
\end{thrm}

\subsection*{Acknowledgments}
This work was supported by the German Research Foundation (DFG) within the scientific network ``A(E)MP - Appearance of the Effective Mass in Polaron Models'' (Grant No. 569490025). The author would like to thank Robert Seiringer and Tobias Schmidt for helpful comments on an earlier version of the manuscript. 

\subsection*{AI statement} Proposition \ref{Proposition: Lower bound on sigma} was inspired by a discussion with ChatGPT about the variational formula \eqref{Equation: Variational problem MV}. The original proof of Proposition \ref{Proposition: Expected boson number in terms of point process} was simplified based on a suggestion by ChatGPT. Besides this, AI tools have only been used for the purpose of proofreading and literature search.

\section{Idea of proof: stochastic comparison of the polaron and the van Hove Hamiltonian}
\label{Section: idea of proof}
We briefly summarize the main idea behind our proofs. Besides \eqref{Assumption: Assumption 1}, which will be a standing assumption throughout the article, we will for the time being assume that \eqref{Equation: Assumption regularity} holds and that $\omega$ is massive, which guarantees in particular that $H_\alpha(0)$ has a spectral gap \cite[Theorem 2.1]{Mol06}, i.e.\ that $E_\alpha(0)$ is an isolated eigenvalue. 
We denote by
\begin{equation*}
	\mathcal I \coloneqq \{ (s, t, u) \in \R^3:\, s<t, \, u> 0\}
\end{equation*}
the set of {\em marked intervals}, where we identify $(s, t, u) \in \mathcal I$ with the interval $[s, t) \subset \R$ equipped with the mark $u> 0$.  For the proof of our results, we will compare two point processes on $\mathcal I$, i.e.\ two random collections of marked intervals. As usual, point processes on $\mathcal I$ will be defined as random integer-valued measures on $\mathcal I$, where the atoms of the measure can be thought of as the marked intervals contained in the process. On that note, let $\mathbf N(\mathcal I)$ denote the configuration space of point processes on $\mathcal I$ i.e.\ the set of all measures $\xi$ on $\mathcal I$ with $\xi(A)\in \N$ for all relatively compact $A \in \mathcal B(\mathcal I)$.
Equivalently, $\mathbf N(\mathcal I)$ is the set of all measures of the form $\xi = \sum_{n=1}^{N(\xi)} \delta_{I_n}$ where $(I_n)_{1 \leq n \leq N(\xi)}$ is a sequence in $\mathcal I$ that does not accumulate, where $\delta_{I_n}$ denotes for $n\in \N$ the Dirac measure centered at $I_n$, and where $N(\xi) \in \N \cup \{\infty\}$ denotes the total mass of $\xi$, i.e.\ the total number of marked intervals contained in $\xi$. We additionally denote by 
\begin{equation*}
	\mathbf N_{\operatorname{f}}(\mathcal I) \coloneqq \{\xi \in \mathbf N(\mathcal I):\, \xi(\mathcal I)< \infty \}
\end{equation*}
the set of all finite measures contained in $\mathbf N(\mathcal I)$.
As usual, we equip $\mathbf N(\mathcal I)$ with the $\sigma$-algebra generated by the evaluation maps $\xi \mapsto \xi(A)$, $A\in \mathcal B(\mathcal I)$.

For two probability measures $\mathbb P_1$ and $\mathbb P_2$ on some partially ordered measurable space $(\Sigma, \mathcal F)$, we write $\mathbb P_1 \preceq \mathbb P_2$ if $\int f \mathrm d\mathbb P_1 \leq \int f \mathrm d\mathbb P_2$ for all increasing, bounded and measurable $f:\Sigma \to \R$. We then say that $\mathbb P_2$ {\em dominates} $\mathbb P_1$.
For our proofs, we will assign two probability measures $\widehat{\mathbf Q}_{\alpha, T}$ and $\mathbf Q_{\alpha, T}^+$ on $\mathbf N_{\operatorname{f}}(\mathcal I)$ to the Hamiltonians $H_\alpha(0)$ and $H_\alpha^+$ and compare them in this sense, where $\mathbf N_{\operatorname{f}}(\mathcal I)$ is equipped with the canonical partial order defined by $\xi_1 \leq \xi_2$ iff $\xi_1(A) \leq \xi_2(A)$ for all $A\in \mathcal B(\mathcal I)$. The measure $\hatQ$ will be the natural generalization of the point process associated to the Fröhlich polaron \cite{MukherjeeVaradhan.2020} to the regular models considered here, see Sections \ref{Section: FKG Gaussian correlation inequality} and \ref{Section: Implications to non-regular polaron models} below.

In order to define the point processes of interest, we notice that Assumption \eqref{Assumption: Assumption 1} implies the existence of a measure kernel $\kappa^+: [0, \infty) \times \mathcal B((0, \infty)) \to [0, \infty)$ such that
\begin{equation}
	\label{Equation: Definition of w and kernel}
	w(t, x) \coloneqq \int_{\R^d} |v(k)|^2 e^{-\omega(k) t} e^{\mathrm i k\cdot x}\, \mathrm dk = \int_{(0, \infty)} e^{-u^2 |x|^2/2}  \, \kappa^+(t, \mathrm du)
\end{equation}
for all $t\geq 0$ and $x\in \R^d$, see Section \ref{Section: Implications to non-regular polaron models} below for details. Let $\mathbf Q_{\alpha, T}^+$ be the law of a Poisson point process on $\mathcal I$ with intensity measure 
\begin{equation}
	\label{Equation: intensity measure of Qplus}
	\mu_{\alpha, T}^+(\mathrm ds \mathrm dt \mathrm du) \coloneqq \alpha \1_{\{0<s<t<T\}} \mathrm ds \mathrm dt \, \kappa^+(t-s, \mathrm du)
\end{equation}
and let $\mathbf E_{\alpha, T}^+$ denote the expectation with respect to $\mathbf Q_{\alpha, T}^+$. For $t\geq 0$, we define $N_t: \mathbf N(\mathcal I) \to \N \cup \{\infty\}$ to be the number of marked intervals overlapping $t$, i.e.\
\begin{equation*}
	N_t(\xi) \coloneqq \xi\big((-\infty, t] \times (t, \infty) \times (0, \infty)\big)
\end{equation*}
for any $\xi \in \mathbf N(\mathcal I)$. We additionally define the $\{0, 1\}$ valued stochastic process $(\mathcal X_t)_{t\geq 0}$ on $\mathbf N(\mathcal I)$ by
\begin{equation}
	\label{Equation: Definition of mathcalX}
	\mathcal X_t \coloneqq \1_{\{N_t > 0\}}
\end{equation}
i.e.\ $\mathcal X_t=1$ if there exists a marked interval that overlaps $t$ and $\mathcal X_t = 0$ else.
As we will show in Section \ref{Section: Strong coupling asymptotics of the vacuum overlap} below, $\mathbf Q_{\alpha, T}^+$ is defined exactly such that we have the representation
\begin{equation}
	\label{Equation: point process representation of vacuum overlap of H+}	
	| \langle \Omega, \phi_\alpha^+ \rangle |^2 = \lim_{T\to \infty} \mathbf Q_{\alpha, T}^+ (\mathcal X_{T/2} = 0)
\end{equation}
where $\phi_\alpha^+$ is the ground state of $H_\alpha^+$. 
We have a similar representation for the  vacuum overlap of the ground state $\phi_\alpha$ of $H_\alpha(0)$ if we replace $\mathbf Q_{\alpha, T}^+$ by a suitable probability measure $\widehat{\mathbf Q}_{\alpha, T}$ which is absolutely continuous with respect to $\mathbf Q_{\alpha, T}^+$. To define the latter, let $\mathbb P$ be the distribution of a two-sided $d$-dimensional Brownian motion on $\R^d$. We denote the expected value taken with respect to $\mathbb P$ by $\mathbb E$ and define for $\xi \in \mathbf N_{\operatorname{f}}(\mathcal I)$
\begin{equation*}
	\phi(\xi) \coloneqq \mathbb E\bigg[\operatorname{exp}\Big(- \tfrac{1}{2}\sum_{(s, t, u) \in \xi} u^2 |X_{s, t}|^2  \Big)  \bigg]
\end{equation*}
where $X_t(x) \coloneqq x_t$ for any $t\in \R$ and $x\in C(\R, \R^d)$ and where $X_{s, t} \coloneqq X_t - X_s$ for $s, t\in \R$ (and where the sum runs over all atoms of $\xi$, counting multiplicities).
 We define the probability measure $\widehat{\mathbf Q}_{\alpha, T}$ by
\begin{equation}
	\label{Equation: Q hat in terms of Q+}
	\widehat{\mathbf Q}_{\alpha, T}(\mathrm d \xi) \propto \phi(\xi) \, \mathbf Q_{\alpha, T}^+(\mathrm d\xi)
\end{equation}
where we denote by $\propto$ equality up to a normalization constant. We denote the expected value with respect to $\widehat{\mathbf Q}_{\alpha, T}$ by $\widehat{\mathbf E}_{\alpha, T}$.
We then have the representation
\begin{equation}
	\label{Equation: Vacuum overlap in terms of point process}
	| \langle \Omega, \phi_\alpha \rangle |^2 = \lim_{T\to \infty} \widehat{\mathbf Q}_{\alpha, T}(\mathcal X_{T/2} = 0),
\end{equation}
see Section \ref{Section: Strong coupling asymptotics of the vacuum overlap} for details. As we will show in the proof of Theorem \ref{Theorem: Main theorem stochastic comparison}, standard results on stochastic comparison between point processes easily yield
\begin{equation}
	\label{Equation: Upper bound on Qhat}
	\widehat{\mathbf Q}_{\alpha, T} \preceq \mathbf Q^+_{\alpha, T}.
\end{equation}
As $\mathcal X_{T/2}$ is increasing, we hence obtain with \eqref{Equation: point process representation of vacuum overlap of H+} and \eqref{Equation: Vacuum overlap in terms of point process} 
\begin{equation*}
	|\langle \Omega, \phi_\alpha \rangle |^2 \geq |\langle \Omega, \phi_\alpha^+ \rangle |^2 = \operatorname{exp}(-\alpha \|v/\omega\|^2)
\end{equation*}
for all $\alpha>0$.
In order to apply a similar argument to the ground state energy and the expected boson number in the ground state, we will show the following representation.
\begin{thrm} 
	\label{Theorem: Ground state energy and expected boson number in terms of point process}
	We have
	\begin{equation}
		\label{Equation: Ground state energy in terms of point process}
		E_\alpha = \lim_{T\to \infty} \partial_{t} \widehat{\mathbf Q}_{\alpha, T}(\mathcal X_t = 0) \big|_{t=0} = \inf_{T>0} \partial_{t} \widehat{\mathbf Q}_{\alpha, T}(\mathcal X_t = 0) \big|_{t=0}
	\end{equation}
	as well as
	\begin{equation}
		\label{Equation: Expected boson number in terms of point process}
		\langle \phi_{\alpha}, \mathbf N \phi_\alpha \rangle = \lim_{T\to \infty}  \frac{1}{T} \int_0^T \widehat{\mathbf E}_{\alpha, T}[N_s] \mathrm ds = \sup_{T>0}  \frac{1}{T} \int_0^T \widehat{\mathbf E}_{\alpha, T}[N_s] \mathrm ds.
	\end{equation}
\end{thrm}
For the proof of Theorem \ref{Theorem: Ground state energy and expected boson number in terms of point process}, we refer the reader to Propositions \ref{Proposition: GSE in terms of point process} and \ref{Proposition: Expected boson number in terms of point process} below.
A corresponding representation can be shown for the ground state energy and expected boson number of $H_\alpha^+$, replacing $\widehat{\mathbf Q}_{\alpha, T}$ by $\mathbf Q_{\alpha, T}^+$. Using that $\mathcal X_t$ and $N_t$ are for every $t\geq 0$ increasing, this hence yields with \eqref{Equation: Upper bound on Qhat}
\begin{equation*}
	E_\alpha \geq -\alpha \|v/\sqrt{\omega}\|^2, \quad \langle \phi_{\alpha}, \mathbf N \phi_\alpha \rangle \leq \alpha \|v/\omega\|^2
\end{equation*}
for all $\alpha>0$. Similar arguments allow us to derive an upper bound on the ground state energy and on the vacuum overlap and a lower bound on the expected boson number at fixed $\alpha>0$. Let us introduce the van Hove Hamiltonian 
\begin{equation*}
	H_{\alpha}^- \coloneqq \mathrm d \Gamma(\omega^-) + \sqrt{\alpha} \varphi(v) \quad \text{ where } \quad \omega^-(k) \coloneqq \omega(k) + \tfrac{1}{2}|k|^2.
\end{equation*}
As we will show in Section \ref{Section: Strong coupling asymptotics of the vacuum overlap} below, if we set
\begin{equation*}
	\kappa^-(t, \mathrm du) \coloneqq \frac{1}{(1+ u^2t)^{d/2}}\, \kappa^+(t, \mathrm du)
\end{equation*}
and denote by $\mathbf Q_{\alpha, T}^-$ the law of a Poisson point process on $\mathcal I$ with intensity measure 
\begin{equation*}
		\mu_{\alpha, T}^-(\mathrm ds \mathrm dt \mathrm du) \coloneqq \alpha \1_{\{0<s<t<T\}} \mathrm ds \mathrm dt \, \kappa^-(t-s, \mathrm du)
\end{equation*}
then the ground state $\phi_\alpha^-$ of $H_\alpha^-$ satisfies
\begin{equation*}
	| \langle \Omega, \phi_\alpha^- \rangle |^2 = \lim_{T\to \infty} \mathbf Q_{\alpha, T}^-(\mathcal X_{T/2} = 0).
\end{equation*}
Since $\mathbf Q_{\alpha, T}^+$, $\mathbf Q_{\alpha, T}^-$ are Poisson point processes whose intensity measures $\mu_{\alpha, T}^+$, $\mu_{\alpha, T}^-$ satisfy
\begin{equation*}
		\mu_{\alpha, T}^+(\mathrm ds \mathrm dt \mathrm du) = (1+ u^2|t-s|)^{d/2}	\mu_{\alpha, T}^-(\mathrm ds \mathrm dt \mathrm du)
\end{equation*}
we have
\begin{equation}
	\label{Equation: Q hat in terms of Q-}
	\widehat{\mathbf Q}_{\alpha, T}(\mathrm d \xi) \propto \phi(\xi) \prod_{(s, t, u)\in \xi} (1+ u^2 |t-s|)^{d/2} \mathbf Q_{\alpha, T}^-(\mathrm d\xi).
\end{equation}
As we will see in the proof of Theorem \ref{Theorem: Main theorem stochastic comparison} below, this yields with the Gaussian correlation inequality the lower bound 
\begin{equation}
	\label{Equation: Lower bound on Qhat}
	\widehat{\mathbf Q}_{\alpha, T} \succeq \mathbf Q^-_{\alpha, T}
\end{equation}
which in turn yields with  \eqref{Equation: Vacuum overlap in terms of point process} and Theorem \ref{Theorem: Ground state energy and expected boson number in terms of point process}
\begin{equation*}
	 |\langle \Omega, \phi_\alpha \rangle |^2 \leq \operatorname{exp}(-\alpha \|v/\omega^-\|^2), \quad E_\alpha \leq -\alpha \|v/\sqrt{\omega^-}\|^2, \quad \langle \phi_{\alpha}, \mathbf N \phi_\alpha \rangle \geq \alpha \|v/\omega^-\|^2
\end{equation*}
for all $\alpha>0$. However, for the proof of Theorems \ref{Theorem: strong-coupling asymptotics of vacuum overlap} and \ref{Theorem: strong-coupling asymptotics expected boson number} the lower bound \eqref{Equation: Lower bound on Qhat} is not sufficient and we would ideally like to show that the upper bound \eqref{Equation: Upper bound on Qhat} becomes asymptotically sharp in the strong-coupling limit. We will show this with respect to two weaker senses of order between the probability measures on $\mathbf N_{\mathrm f}(\mathcal I)$, which we will define in the following. For probability measures $\mathbf Q_1, \mathbf Q_2$ on $\mathbf N_{\mathrm f}(\mathcal I)$, we write
	\begin{enumerate}[label=(\roman*)]	
		\item $\mathbf Q_1 \preceq_{\operatorname{RT}} \mathbf Q_2$ if
		\begin{equation*}
			\mathbf Q_1 \circ \mathcal X^{-1} \preceq \mathbf Q_2 \circ \mathcal X^{-1},
		\end{equation*}
		\item $\mathbf Q_1 \preceq_{\operatorname{MG}} \mathbf Q_2$ if for all measurable functions $f:\mathcal I \to [0, \infty)$ for which $f(s, t, u_1) = f(s, t, u_2)$ for all $s<t$ and $u_1, u_2 > 0$, we have 
		\begin{equation*}
			\int_{\mathbf N_{\mathrm f}(\mathcal I)} e^{\int f \mathrm d \xi} \, \mathbf Q_1(\mathrm d\xi) \leq \int_{\mathbf N_{\mathrm f}(\mathcal I)} e^{\int f \mathrm d \xi} \, \mathbf Q_2(\mathrm d\xi).
		\end{equation*}
	\end{enumerate}
As usual, $\mathbf Q_i \circ \mathcal X^{-1}$ denotes here the distribution of $\mathcal X$ under $\mathbf Q_i$ and the set $\{0, 1\}^{[0, \infty)}$ is equipped with the pointwise partial order.
We point out that $\mathbf Q_1 \preceq \mathbf Q_2$ implies that $\mathbf Q_1 \preceq_{\operatorname{RT}} \mathbf Q_2$ and $\mathbf Q_1 \preceq_{\operatorname{MG}} \mathbf Q_2$ hold. The main difficulty in the proofs of Theorems \ref{Theorem: strong-coupling asymptotics of vacuum overlap} and \ref{Theorem: strong-coupling asymptotics expected boson number} will be to show that the upper bound \eqref{Equation: Upper bound on Qhat} becomes asymptotically sharp in the strong-coupling limit with respect to $\preceq_{\operatorname{RT}}$ and $\preceq_{\operatorname{MG}}$.

\begin{thrm}
	\label{Theorem: Main theorem stochastic comparison}
	The following holds.
	\begin{enumerate}[label=(\roman*)]	
		\item For every $\alpha>0$ and $T\geq 0$ we have
		\begin{equation*}
			\mathbf Q^-_{\alpha, T} \preceq \widehat{\mathbf Q}_{\alpha, T} \preceq \mathbf Q^+_{\alpha, T}.
		\end{equation*}
		\item For every $\varepsilon\in (0, 1)$ and $T>0$ there exists some $\alpha_0>0$ such that for all $\alpha \geq \alpha_0$
		\begin{equation*}
			\widehat{\mathbf Q}_{\alpha, T} \succeq_{\operatorname{RT}}  \mathbf Q_{(1-\varepsilon)\alpha, T}^+, \quad \widehat{\mathbf Q}_{\alpha, T} \succeq_{\operatorname{MG}}  \mathbf Q_{(1-\varepsilon)\alpha, T}^+.
		\end{equation*}
	\end{enumerate}	
\end{thrm}
For the proof of Theorem \ref{Theorem: Main theorem stochastic comparison}, we refer the reader to Propositions \ref{Propostion: First bounds on Qhat}, \ref{Proposition: Lower bound for Renewal transform} and \ref{Proposition: lower bound MGF} below.
Combining Theorem \ref{Theorem: Main theorem stochastic comparison} with the representation of the expected boson number given in Theorem  \ref{Theorem: Ground state energy and expected boson number in terms of point process} and the identity for the vacuum overlap given in \eqref{Equation: Vacuum overlap in terms of point process} will then yield the proof of Theorems \ref{Theorem: strong-coupling asymptotics of vacuum overlap} and \ref{Theorem: strong-coupling asymptotics expected boson number}.

For the proof of the upper and lower bounds on the effective mass, let us introduce for $\xi \in \Nfinite$ the Gaussian measure
\begin{equation}
	\label{Equation: Definition of Pxi}
	\mathbb P_\xi(\mathrm dX) \propto \operatorname{exp}\Big(- \tfrac{1}{2}\sum_{(s, t, u) \in \xi} u^2 |X_{s, t}|^2  \Big) \, \mathbb P(\mathrm dX)
\end{equation}
and set
\begin{equation}
	\label{Equation: definition of sigma}
	\sigma_T^2(\xi) \coloneqq d^{-1} \mathbb E_\xi[ |X_{0, T}|^2]
\end{equation}
where $\mathbb E_\xi$ denotes the expectation with respect to $\mathbb P_\xi$. 
We then have
\begin{equation}
	\label{Equation: Effective mass in terms of point process}
	m_{\operatorname{eff}}(\alpha) = \Big(\lim_{T\to \infty} \widehat{\mathbf E}_{\alpha, T}[\sigma^2_T/T] \Big)^{-1}
\end{equation}
see either \cite[Theorem 3]{Pol26} or combine the proof of the central limit theorem given in \cite{BetzPolzer.2023} with the representation of the effective mass as the inverse of the limiting diffusion constant given in \cite{DySp20}. As $\xi \mapsto \sigma_T^2(\xi)$ is decreasing (see \cite[Lemma 3.1]{BetzPolzer.2023} or Lemma \ref{Lemma: sigma2 decreasing} below), we have with Theorem \ref{Theorem: Main theorem stochastic comparison}
\begin{equation}
	\label{Equation: Sandwich effective mass}
	\Big( \lim_{T\to \infty} \mathbf E^-_{\alpha, T}[\sigma^2_T/T] \Big)^{-1} \leq m_{\operatorname{eff}}(\alpha) \leq \Big( \lim_{T\to \infty} \mathbf E^+_{\alpha, T}[\sigma^2_T/T] \Big)^{-1}
\end{equation}
(where existence of the limits follows from renewal-theoretic arguments).
The upper and lower bounds on the effective mass given in Theorem \ref{Theorem: strong-coupling asymptotics of effective mass} will follow from \eqref{Equation: Sandwich effective mass} after deriving suitable upper and lower bounds on $\sigma_T^2$, see Propositions \ref{Proposition: Lower bound on sigma} and \ref{Proposition: Upper bound on sigma}.

\section{Positive associations and the FKG-Gaussian correlation inequality}
\label{Section: FKG Gaussian correlation inequality}
In the following, we will prove the estimate $\mathbf Q^-_{\alpha, T} \preceq \widehat{\mathbf Q}_{\alpha, T} \preceq \mathbf Q^+_{\alpha, T}$ and collect some additional tools that will be central for our further discussion. Throughout the section, we will assume that \eqref{Assumption: Assumption 1} and \eqref{Equation: Assumption regularity} hold. Of great utility will be the Gaussian correlation inequality, which states that for a centered $n$-dimensional Gaussian measure $\mu$ and any convex and symmetric (with respect to the point reflection through the origin) sets $A_1, A_2 \subseteq \R^n$
\begin{equation*}
	\label{Eqaution: GC sets}
	\mu(A_1 \cap A_2) \geq \mu(A_1)\mu(A_2).
\end{equation*}
A function $f:\R^n \to \R$ is called {\em quasi-concave} if for every $a \in \R$ its superlevel set $f^{-1}([a, \infty) )$ is convex, and {\em quasi-convex} if for every $a \in \R$ its sublevel set $f^{-1}((-\infty, a] )$ is convex. In its functional form, the Gaussian correlation inequality states that for all symmetric quasi-concave $f_1, \hdots, f_k : \R^n \to [0, \infty)$, every symmetric quasi-convex $g:\R^n  \to [0, \infty)$ and every $l\in \{1, \hdots, k\}$
\begin{equation*}
	\label{Equation: FGC}
	\mathbb E_\mu\Big[ \prod_{i=1}^k f_i  \Big] \geq \mathbb E_\mu\Big[ \prod_{i=1}^l f_i  \Big] \cdot \mathbb E_\mu\Big[ \prod_{i=l+1}^k f_i \Big], \quad \mathbb E_\mu\Big[g \cdot \prod_{i=1}^k f_i\Big] \leq \mathbb E_\mu[g] \cdot \mathbb E_\mu\Big[\prod_{i=1}^k f_i\Big] \tag{GCI}
\end{equation*}
see for example \cite[Proposition 5.1]{BetzPolzer.2022} for a proof.
We call a function $f:C(\R, \R^d)\to \R$ a {\em symmetric quasi-concave/quasi-convex cylinder function}, if there exist $t_1, \hdots, t_n \in \R$ and a symmetric quasi-concave/quasi-convex function $\tilde f:\R^{dn} \to \R$ such that $f = \tilde f \circ  (X_{t_1}, \hdots, X_{t_n})$, where $X_t$ denotes for $t\in \R$ the projection $C(\R, \R^d) \to \R^d$, $x\mapsto x_t$. 
As $\mathbb P_\xi$ is for every $\xi \in \mathbf N_{\operatorname{f}}(\mathcal I)$ a centered Gaussian measure, we have for all symmetric quasi-concave cylinder functions $f_1, \hdots, f_k: C(\R, \R^d) \to [0, \infty)$, every symmetric quasi-convex cylinder function $g:C(\R, \R^d)  \to [0, \infty)$ and every $l\in \{1, \hdots, k\}$
\begin{equation}
	\label{Eqaution: FGC for Pxi} 
	\mathbb E_\xi\Big[ \prod_{i=1}^k f_i  \Big] \geq \mathbb E_\xi\Big[ \prod_{i=1}^l f_i  \Big] \cdot \mathbb E_\xi\Big[ \prod_{i=l+1}^k f_i  \Big], \quad \mathbb E_\xi\Big[g \cdot \prod_{i=1}^k f_i\Big] \leq \mathbb E_\xi[g] \cdot \mathbb E_\xi\Big[\prod_{i=1}^k f_i\Big]. \tag{GCII}
\end{equation}
In the following, we will discuss some applications of the Gaussian correlation inequality to $\hatQ$. 
We start by proving the bound $\mathbf Q^-_{\alpha, T} \preceq \widehat{\mathbf Q}_{\alpha, T} \preceq \mathbf Q^+_{\alpha, T}$ given in Theorem \ref{Theorem: Main theorem stochastic comparison}.

\begin{prop}
	\label{Propostion: First bounds on Qhat}
	For every $\alpha>0$ and $T\geq 0$ we have 
	\begin{equation*}
		\mathbf Q^-_{\alpha, T} \preceq \widehat{\mathbf Q}_{\alpha, T} \preceq \mathbf Q^+_{\alpha, T}.
	\end{equation*}
\end{prop}

\begin{proof}
	By the definition of $\hatQ$ given in \eqref{Equation: Q hat in terms of Q+}, the Papangelou intensity $\gamma^+$ of $\widehat{\mathbf Q}_{\alpha, T}$ with respect to $\mathbf Q_{\alpha, T}^+$ is given by
	\begin{equation}
		\label{Equation: Definition of Papangelou intensity}
		\gamma^+: \mathcal I \times \mathbf N_{\operatorname{f}}(\mathcal I) \to [0, \infty), \quad \gamma^+(s, t, u, \xi) \coloneqq \frac{\phi(\xi + \delta_{(s, t, u)})}{\phi(\xi)} = \mathbb E_{\xi}\big[e^{-u^2 |X_{s, t}|^2/2}\big].
	\end{equation}
	Since $\gamma^+ \leq 1$ we have $\hatQ \preceq \mathbf Q^+_{\alpha, T}$ by \cite[Theorem 1.1]{GK97}. 
	On the other hand, by \eqref{Equation: Q hat in terms of Q-} the Papangelou intensity $\gamma^-$ of $\widehat{\mathbf Q}_{\alpha, T}$ with respect to $\mathbf Q_{\alpha, T}^-$ is given by
	\begin{equation*}
		\gamma^-: \mathcal I \times \mathbf N_{\operatorname{f}}(\mathcal I) \to [0, \infty), \quad \gamma^-(s, t, u, \xi) \coloneqq \frac{\phi(\xi + \delta_{(s, t, u)})}{\phi(\xi)}  \cdot \big(1 + u^2|t-s|\big)^{d/2}.
	\end{equation*}
	By \eqref{Equation: FGC}, we have
	\begin{equation*}
		\phi(\xi + \delta_{(s, t, u)}) \geq  \mathbb E \Big[ e^{-u^2 |X_{s, t}|^2/2 } \Big] \cdot  \mathbb E \Big[\prod_{(\tilde s, \tilde t, \tilde u) \in \xi }e^{-\tilde u^2 |X_{\tilde s, \tilde t}|^2/2 } \Big] =  \frac{1}{(1+ u^2|t-s|)^{d/2}} \cdot \phi(\xi) 
	\end{equation*}
	such that $\gamma^- \geq 1$ and hence $\widehat{\mathbf Q}_{\alpha, T} \succeq \mathbf Q^-_{\alpha, T}$.
\end{proof}

As a next application of the Gaussian correlation inequality, we will show that $\hatQ$ has positive associations, i.e.\ for all increasing, measurable and bounded functions $F, G: \mathbf N_{\operatorname{f}}(\mathcal I) \to \R$
\begin{equation}
	\label{Equation: FKG for Qhat}
	\widehat{\mathbf E}_{\alpha, T}[FG] \geq \widehat{\mathbf E}_{\alpha, T}[F] \widehat{\mathbf E}_{\alpha, T}[G]. \tag{FKG}
\end{equation}
By a truncation argument one then has $\widehat{\mathbf E}_{\alpha, T}[FG] \geq \widehat{\mathbf E}_{\alpha, T}[F] \widehat{\mathbf E}_{\alpha, T}[G]$ for $F, G$ increasing, measurable and non-negative, as well as $\widehat{\mathbf E}_{\alpha, T}[FG] \leq \widehat{\mathbf E}_{\alpha, T}[F] \widehat{\mathbf E}_{\alpha, T}[G]$ for $F$ increasing, $G$ decreasing, both measurable as well as bounded or non-negative.

\begin{lemma}
	\label{Lemma: Expected value of qc function decreasing in xi}
	For all symmetric quasi-concave cylinder functions $f_1, \hdots, f_k: C(\R, \R^d) \to [0, \infty)$ the function $\xi \mapsto \mathbb E_{\xi}\big[\prod_{i=1}^k f_i]$ is increasing. For all symmetric quasi-convex cylinder functions $g: C(\R, \R^d) \to [0, \infty)$ the function $\xi \mapsto \mathbb E_{\xi}\big[g]$ is decreasing.
\end{lemma}

\begin{proof}
	If $\xi_1, \xi_2 \in\mathbf N_{\operatorname{f}}(\mathcal I)$ are such that $\xi_1 \leq \xi_2$ then we have with \eqref{Eqaution: FGC for Pxi}
	\begin{align*}
		\mathbb E_{\xi_2}\Big[\prod_{i=1}^k f_i \Big] &= \frac{{\phi(\xi_1)}}{\phi(\xi_2)}\mathbb E_{\xi_1}\Big[  \prod_{i=1}^k f_i  \prod_{(s,t, u) \in \xi_2 \setminus \xi_1} e^{-u^2|X_{s, t}|^2/2 } \Big] \\
		&\geq \frac{{\phi(\xi_1)}}{\phi(\xi_2)} \mathbb E_{\xi_1}\Big[\prod_{i=1}^k f_i  \Big] \mathbb E_{\xi_1}\Big[\prod_{(s,t, u) \in \xi_2 \setminus \xi_1} e^{-u^2|X_{s, t}|^2/2 } \Big] = \mathbb E_{\xi_1}\Big[ \prod_{i=1}^k f_i\Big].
	\end{align*}
	In the same manner, one can show that $\xi \mapsto \mathbb E_{\xi}\big[g]$ is decreasing.
\end{proof}

\begin{prop}
	\label{Propostion: FKG for Qhat}
	The measure $\hatQ$ has positive associations, i.e.\ \eqref{Equation: FKG for Qhat} holds for all increasing, measurable and bounded functions $F, G: \mathbf N_{\operatorname{f}}(\mathcal I) \to \R$.
\end{prop}

\begin{proof}
	Let $\gamma^+$ denote the Papangelou intensity of $\hatQ$ with respect to $\mathbf Q^+_{\alpha, T}$, recall \eqref{Equation: Definition of Papangelou intensity}.
	By Lemma \ref{Lemma: Expected value of qc function decreasing in xi}, the function $ \xi \mapsto \gamma^+(I, \xi)$ is for every $I \in \mathcal I$ increasing and hence $\hatQ$ has positive associations by \cite[Corollary 1.2]{GK97}.
\end{proof}

Proposition \ref{Propostion: FKG for Qhat} in particular implies monotonicity of expected values of increasing/decreasing local functions in the volume $[0, T]$.
We denote for $\xi \in \mathbf N(\mathcal I)$ and $0\leq s < t$ by $\xi_{s, t}$ the restriction of $\xi$ to all marked intervals that fall into $[s, t]$, that is
\begin{equation*}
	\xi_{s, t}(A) \coloneqq \xi\big( ( [s, t]^2 \times (0, \infty)) \cap A \big) \text{ for all }A\in \mathcal B(\mathcal I)
\end{equation*}
and define
\begin{equation*}
	\pi_{s, t}: \mathbf N(\mathcal I) \to  \mathbf N(\mathcal I), \quad \xi \mapsto \xi_{s, t}.
\end{equation*}
We denote by $\theta_t \xi$ the translation of marked intervals by $-t$, that is
\begin{equation*}
	\theta_t \xi(A) \coloneqq \xi(A  + (t, t, 0)) \text{ for all }A\in \mathcal B(\mathcal I).
\end{equation*}

\begin{prop}
	\label{Proposition: split Q in two parts by conditioning}
	We have for all $t\in (0, T)$
	\begin{equation*}
		\widehat{\mathbf Q}_{\alpha, T}\big((\pi_{0, t}, \theta_{t}\pi_{t, T} ) \in \, \cdot \, |\mathcal X_{t} = 0\big) = 	\widehat{\mathbf Q}_{\alpha, t} \otimes \widehat{\mathbf Q}_{\alpha, T - t}.
	\end{equation*}
	In particular, we have for all $0< s < t < T$
	\begin{equation*}
		\widehat{\mathbf Q}_{\alpha, T}\big(\theta_s\pi_{s, t} \in \, \cdot \, |\mathcal X_{s} = \mathcal X_t = 0\big) = 	\widehat{\mathbf Q}_{\alpha, t-s}.
	\end{equation*}
\end{prop}

\begin{proof}
	We notice that by the restriction and mapping theorem for Poisson point processes (see e.g.\ \cite{LastPenrose.2017})
	\begin{equation*}
		\mathbf Q^+_{\alpha, T}((\pi_{0, t}, \theta_{t}\pi_{t, T} ) \in \, \cdot \, |\mathcal X_{t} = 0) = 	\mathbf Q_{\alpha, t}^+ \otimes \mathbf Q_{\alpha, T-t}^+.
	\end{equation*}
	The statement readily follows from the definition of $\widehat{\mathbf Q}_{\alpha, T}$ after noticing that by independence and stationarity of Brownian increments, we have on the event $\{\mathcal X_{t} = 0\}$
	\begin{equation*}
		\phi(\xi) = \phi(\xi_{0, t})  \phi(\xi_{t, T}) = \phi(\xi_{0, t})  \phi(\theta_{t}\xi_{t, T}). \qedhere
	\end{equation*}
\end{proof}

\begin{cor}
	Assume a measurable, bounded and increasing function $F: \mathbf N_{\operatorname{f}}(\mathcal I)\to \R$ depends only on marked intervals in $[0, T_1]$, i.e.\ that $F \circ \pi_{0, T_1} = F$ holds. Then for all $T_2\geq T_1$
	\begin{equation*}
		\widehat{\mathbf E}_{\alpha, T_2}[F] \geq \widehat{\mathbf E}_{\alpha, T_1}[F].
	\end{equation*}
\end{cor}

\begin{proof}
	We have by Propositions \ref{Propostion: FKG for Qhat} and \ref{Proposition: split Q in two parts by conditioning}
	\begin{equation*}
		\widehat{\mathbf E}_{\alpha, T_2}[F] = \widehat{\mathbf E}_{\alpha, T_2}[F \circ \pi_{0, T_1}] \geq \widehat{\mathbf E}_{\alpha, T_2}[F \circ \pi_{0, T_1}|\mathcal X_{T_1}=0] = \widehat{\mathbf E}_{\alpha, T_1}[F \circ \pi_{0, T_1}] = \widehat{\mathbf E}_{\alpha, T_1}[F]. \qedhere
	\end{equation*}
	
\end{proof}

One important tool for our further discussion will be the duality between the point process $\widehat{\mathbf Q}_{\alpha, T}$ and the path measure $\widehat{\mathbb P}_{\alpha, T}$ of the polaron defined by
\begin{equation}
	\label{Equation: definition of path measure}
	\widehat{\mathbb P}_{\alpha, T}(\mathrm dX) = \frac{1}{Z_{\alpha, T}} \operatorname{exp}\Big(\frac{\alpha}{2}\int_{[0, T]^2} w(|t-s|, X_{s, t}) \, \mathrm ds \mathrm dt   \Big) \, \mathbb P(\mathrm dX)
\end{equation}
where $\mathbb P$ denotes, as earlier, the distribution of Brownian motion on $\R^d$. The path measure is connected to the semigroup via the Feynman--Kac formula \cite{DySp20}
\begin{equation}
	\label{Equation: FK formula}
	\langle \Omega, e^{-T H_\alpha(P)} \Omega \rangle = \mathbb E\Big[ e^{\mathrm i P \cdot X_{0, T}} \operatorname{exp}\Big(\frac{\alpha}{2}\int_{[0, T]^2} w(|t-s|, X_{s, t}) \, \mathrm ds \mathrm dt   \Big) \Big]
\end{equation}
for all $P\in \R^d$, such that the characteristic function of the increment $X_{0, T}$ under $\hatP$ is given by
\begin{equation*}
	\hatE[e^{\mathrm i P \cdot X_{0, T}}] = \frac{\langle \Omega, e^{-T H_\alpha(P)} \Omega \rangle}{\langle \Omega, e^{-T H_\alpha(0)} \Omega \rangle}.
\end{equation*}
By rewriting $w$ as the Gaussian mixture \eqref{Equation: Definition of w and kernel}, expanding the exponential into a series and interchanging the order of integration we can express $\hatP$ via $\hatQ$ as the mixture of Gaussian measures \cite{MukherjeeVaradhan.2020, BetzPolzer.2022} 
\begin{equation}
	\label{Equation: path measure in terms of point process}
	\hatP(\, \cdot \,) = \int \hatQ(\mathrm d\xi) \, \mathbb P_\xi(\, \cdot \,)
\end{equation}
where $\mathbb P_\xi$ denotes for $\xi \in \Nfinite$ the Gaussian measure defined in \eqref{Equation: Definition of Pxi}.
On the other hand,  $\widehat{\mathbf Q}_{\alpha, T}$ can be expressed in terms of $\hatP$ as a mixture of Poisson point processes.
If, given $X \in C(\R, \R^d)$,
we denote by $\widehat{\mathbf Q}_{\alpha, T}(\,  \cdot \, | X)$ the distribution of a Poisson point process with intensity measure
\begin{equation}
	\label{Equation: random intensity measure}
	e^{-u^2|X_{s, t}|^2/2} \, \mu^+_{\alpha, T}(\mathrm ds  \mathrm dt \mathrm du)
\end{equation}
(recall \eqref{Equation: intensity measure of Qplus} for the definition of $\mu^+_{\alpha, T}$)
then we have the representation
\begin{equation}
	\label{Equation: point process as a mixture of PPP}
	\hatQ(\, \cdot \, ) = \int 	\widehat{\mathbb P}_{\alpha, T}(\mathrm dX) \,\hatQ(\,  \cdot \, | X)
\end{equation}
which can be shown by comparing the Laplace transform of both sides, see \cite{MukherjeeVaradhan.2022, BetzPolzer.2023}.
In other words, $\hatQ$ is the distribution of a Cox process whose random driving measure is given by \eqref{Equation: random intensity measure} where $X \sim \widehat{\mathbb P}_{\alpha, T}$. We point out that the upper bound given in Proposition \ref{Propostion: First bounds on Qhat} can also be shown using \eqref{Equation: point process as a mixture of PPP} as $\hatQ(\,  \cdot \, | X) \preceq \mathbf Q_{\alpha, T}^+$ for any $X \in C([0, \infty), \R^d)$.

We will conclude this section by showing a modification of the {\em FKG-Gaussian correlation inequality} which was introduced in  \cite{Se24b} for log-supermodular centered Gaussian mixtures.

\begin{thrm}[FKG-Gaussian correlation inequality]
	\label{FKG-Gaussian correlation inequality}
	For all symmetric quasi-concave cylinder functions $f_1, \hdots, f_k: C(\R, \R^d) \to [0, \infty)$, every symmetric quasi-convex cylinder function $g:C(\R, \R^d)   \to [0, \infty)$ and every $l\in \{1, \hdots, k\}$
	\begin{align*}
		\hatE \Big[ \prod_{i=1}^k f_i  \Big] &\geq \hatE\Big[ \prod_{i=1}^l f_i  \Big] \cdot \hatE \Big[ \prod_{i=l+1}^k f_i  \Big], \\
		 \hatE \Big[ g \cdot \prod_{i=1}^k f_i  \Big] &\leq  \hatE[g] \cdot \hatE \Big[\prod_{i=1}^k f_i \Big] 
	\end{align*}
\end{thrm}

\begin{proof}[Proof of Theorem \ref{FKG-Gaussian correlation inequality}]
	With the representation \eqref{Equation: path measure in terms of point process}, and the Gaussian correlation inequality \eqref{Eqaution: FGC for Pxi}, we have
	\begin{align*}
		\hatE \Big[ \prod_{i=1}^k f_i  \Big] =
		\int \widehat{\mathbf Q}_{\alpha, T}(\mathrm d\xi)\, \mathbb E_\xi\Big[\prod_{i=1}^k f_i \Big] \geq \int \widehat{\mathbf Q}_{\alpha, T}(\mathrm d\xi)\, \mathbb E_\xi\Big[ \prod_{i=1}^l f_i  \Big]\mathbb E_\xi\Big[\prod_{i=l+1}^k f_i\Big].
	\end{align*}
	Applying Lemma \ref{Lemma: Expected value of qc function decreasing in xi} and Proposition \ref{Propostion: FKG for Qhat} we hence obtain
	\begin{align*}
		\hatE \Big[ \prod_{i=1}^k f_i  \Big] &\geq \Big(\int \widehat{\mathbf Q}_{\alpha, T}(\mathrm d\xi) \, \mathbb E_\xi\Big[ \prod_{i=1}^l f_i \Big] \Big) \cdot \Big(\int \widehat{\mathbf Q}_{\alpha, T}(\mathrm d\xi) \, \mathbb E_\xi\Big[\prod_{i=l+1}^k f_i\Big] \Big)
	\end{align*}
	which yields the first inequality after another application of \eqref{Equation: path measure in terms of point process}. The second inequality follows in the same manner.
\end{proof}

\section{Strong-coupling asymptotics of the ground state energy and the vacuum overlap}
\label{Section: Strong coupling asymptotics of the vacuum overlap}
In this section, we will derive the strong-coupling asymptotics of the vacuum overlap and the ground state energy, thereby proving Theorem \ref{Theorem: strong-coupling asymptotics of vacuum overlap}. Throughout the section, we will assume that \eqref{Assumption: Assumption 1} and \eqref{Equation: Assumption regularity} hold. The proof will mainly consist of the following two steps.
\begin{enumerate}
	\item We express the ground state energy and the vacuum overlap in terms of the distribution of $\mathcal X$ under the probability measure $\hatQ$.
	\item We prove the bound $\mathbf Q^+_{(1-\varepsilon)\alpha, T} \preceq_{\operatorname{RT}}  \widehat{\mathbf Q}_{\alpha, T}$ given in Theorem \ref{Theorem: Main theorem stochastic comparison}.
\end{enumerate}
For both tasks it will be useful to use an alternative characterization of the distribution of $\mathcal X$ under $\widehat{\mathbf Q}_{\alpha, T}$, namely as the {\em renewal transform} of the spectral measure of $H_\alpha(0)$ with respect to the vacuum $\Omega$.
Let $\mu$ be a probability measure on $\R$ with support bounded from below, finite mean $m_\mu = \int x \, \mu(\mathrm dx)$ and Laplace transform
\begin{equation*}
	\mathcal L[\mu](t) \coloneqq \int_{[E_\mu, \infty)} e^{-tx} \, \mu(\mathrm dx)
\end{equation*}
where $E_\mu \coloneqq \inf \operatorname{supp}(\mu)$ denotes the bottom of the support of $\mu$. We equip
\begin{equation*}
	\mathcal D \coloneqq \{y:[0, \infty)\to \{0, 1\}:\, y \text { is càdlàg} \}
\end{equation*}
with the $\sigma$-algebra generated by the projections $(Y_t)_{t\geq 0}$ defined by $Y_t:\mathcal D \to \{0, 1\}$, $Y_t(y) \coloneqq y_t$, for $y\in \mathcal D$ and $t\geq 0$.
As we showed in \cite[Theorem 4.1]{HinrichsPolzer.2025}, there exists a unique probability measure $\mathbf R[\mu]$ on $\mathcal D$ under which the canonical stochastic process $Y = (Y_t)_{t\geq 0} = \id_{\mathcal D}$ satisfies
\begin{enumerate}
	\item \label{Item: first property renewal transform} $Y_0 = 0$ almost surely
	\item The first {\em dormant period} $d_1 \coloneqq \inf \{t>0: Y_t = 1\}$ is exponentially distributed\footnote{We call a random variable which is a.s.\ infinite exponentially distributed with rate $0$ in order to cover the case where $\mu$ is a Dirac measure.} and, provided that $\mu$ is not a Dirac measure, independent of the first {\em active period} $a_1 \coloneqq \inf \{t>d_1: Y_t = 0\} - d_1$ (which might be infinite with positive probability).
	\item Conditional on $\{d_1 + a_1 < \infty\}$ (provided that $\mu$ is not a Dirac measure) the process regenerates at $T_1 = d_1 + a_1$, meaning that the process $(Y_{t+T_1})_{t\geq 0}$ is independent of $(d_1, a_1)$ and has the same distribution as $Y$
	\item \label{Item: last property renewal transform} We have for all $t\geq 0$
	\begin{equation*}
		e^{tE_\mu} \mathcal L[\mu](t)  = \mathbf R[\mu](Y_t = 0).
	\end{equation*}
\end{enumerate}
We call $\mathbf R[\mu]$ the {\em renewal transform} of $\mu$. Additionally, we define $\mathbf R_T[\mu]$ to be the distribution of $(Y_t)_{0\leq t \leq T}$ under $\mathbf R[\mu]$ conditionally on the event $\{Y_T = 0\}$ and call $\mathbf R_T[\mu]$ the  {\em renewal transform in finite volume} $[0, T]$. The finite-dimensional distributions of $\mathbf R_T[\mu] $ can be expressed in terms of the Laplace transform as
\begin{equation}
	\label{Equation: fidis of finite volume renewal transform}
	\forall 0 = t_0\leq t_1 \leq \hdots \leq t_n \leq t_{n+1} = T: \quad \mathbf R_T[\mu](Y_{t_1} = 0, \hdots, Y_{t_n} = 0) = \frac{1}{\mathcal L[\mu](T)} \prod_{i=0}^n \mathcal L[\mu](t_{i+1} - t_i).
\end{equation}
Notice that we have by the dominated convergence theorem
\begin{equation*}
	\mu(\{E_\mu\}) = \lim_{T\to \infty} e^{TE_\mu} \mathcal L[\mu](T)   = \lim_{T\to \infty}\mathbf R[\mu](Y_{T} = 0).
\end{equation*}
As we showed in \cite[Theorem 4.5]{HinrichsPolzer.2025}, this remains true if we condition $Y$ to be zero at a sufficiently large distance to $T$. That is, we have for all $\lambda\in (0, 1)$
\begin{equation}
	\label{Eqaution: mass of E in terms of renewal transform}
	\mu(\{E_\mu\})  = \lim_{T\to \infty} \mathbf R_T[\mu](Y_{\lambda T} = 0).
\end{equation}
As we saw in the proof of \cite[Theorem 4.1]{HinrichsPolzer.2025}, $\mathbf R[\mu]$ can be explicitly constructed in the following way: let
\begin{equation}
	\label{Equation: definition set of unlabelled intervals}
	\mathcal J \coloneqq \{ (s, t)\in \R^2: \, s < t\}
\end{equation}
denote the set of (unmarked) intervals, where we identify $(s, t) \in \mathcal J$ with the interval $[s, t)$.
We define $(\mathcal Y_t)_{t\geq 0}$ on $\mathbf N(\mathcal J)$ by
\begin{equation*}
	\mathcal Y_t(\xi) \coloneqq \1_{ \{\xi((-\infty, t] \times (t, \infty)) > 0 \} }
\end{equation*}
i.e. $\mathcal Y_t=1$ if there exists an interval overlapping $t$, and $\mathcal Y_t=0$ else.
Let $\Gamma[\mu]$ denote the law of a Poisson point process on $\mathcal J$ with intensity measure
\begin{equation*}
	\Phi[\mu](t-s) \1_{\{0< s < t\}} \, \mathrm ds \mathrm dt \,  \quad \text{ where } \quad \Phi[\mu](t) \coloneqq \partial_t^2 \log\big(\mathcal L[\mu](t)\big).
\end{equation*}
Then the renewal transform of $\mu$ is given by the law of $\mathcal Y$ under $\Gamma[\mu]$, i.e.\ we have
\begin{equation}
	\label{Equation: General construction renewal transform} 
	\mathbf R[\mu] =\Gamma[\mu]\circ \mathcal Y^{-1}.
\end{equation}
Assuming $\mu$ is not a Dirac measure, the renewal structure of $\Gamma[\mu]$ becomes apparent after identifying the measure $\Gamma[\mu]$ as the law of an $M/G/\infty$ queue with arrival intensity $\beta_\mu$ and service time distribution with density $\rho_\mu$ given by
\begin{equation}
	\label{Equation: intensity and service time disitrbution for Gamma(mu)}
	\beta_\mu  \coloneqq m_\mu-E_\mu, \quad \rho_\mu(t) \coloneqq \frac{1}{m_\mu-E_\mu} \Phi[\mu](t)
\end{equation}
where a customer arriving at time $s$ and departing at time $t$ contributes the atom $(s, t)$ to the Poisson point process. Notice that the process regenerates at the end of the first busy cycle, i.e.\ at the first time after the first arrival at which the queue is empty again.
If $\Gamma_T[\mu]$ denotes the restriction of $\Gamma[\mu]$ to $[0, T]^2$, i.e.\ the law of a Poisson point process with intensity measure 
\begin{equation*}
	\Phi[\mu](t-s) \1_{\{0< s < t< T\}} \, \mathrm ds \mathrm dt,
\end{equation*}
then $\Gamma_T[\mu]$ is the law of all customers of the queue that arrive before $T$, conditionally on no customer being present at time $T$. In particular, we obtain with \eqref{Equation: General construction renewal transform}
\begin{equation}
	\label{Equation: Finite volume renewal transform in terms of point process}
	\mathbf R_T[\mu] = \Gamma_T[\mu]\circ \mathcal Y_{|T}^{-1} \quad \text{ where } \quad  \mathcal Y_{|T} \coloneqq (\mathcal Y_t)_{0\leq t\leq T}.
\end{equation}

	As we showed in \cite[Theorem 4.1]{HinrichsPolzer.2025}, the first dormant period $d_1$ is under $\mathbf R[\mu]$ exponentially distributed with rate $m_\mu-E_\mu$. It is not hard to see that this implies $m_\mu-E_\mu = -\partial_t \mathbf R[\mu](Y_t = 0)|_{t= 0}$. The following proposition gives an analogous identity in terms of the finite-volume renewal transforms.

\begin{prop}
	\label{Proposition: GSE in terms of renewal transform}
	Let $\mu$ be a probability measure with lower bounded support and finite mean. Then
	\begin{equation*}
		m_\mu-E_\mu = - \lim_{T\to \infty} \partial_t \mathbf R_T[\mu](Y_t = 0)|_{t= 0}.
	\end{equation*}
\end{prop}

\begin{proof}
	Using \eqref{Equation: Finite volume renewal transform in terms of point process}, we have
	\begin{align*}
		\partial_t \mathbf R_T[\mu](Y_t = 0) &= \partial_t \exp\Big(-\int_0^t \mathrm du \int_t^T \mathrm dv \, \Phi[\mu](v-u) \Big)\\
		&= \Big(-\int_t^T \mathrm dv \, \Phi[\mu](v - t)  + \int_0^t \mathrm du \, \Phi[\mu](t-u) \Big) \exp\Big(-\int_0^t \mathrm du \int_t^T \mathrm dv \, \Phi[\mu](v-u) \Big)
	\end{align*}
	such that
	\begin{equation*}
		-\lim_{T\to \infty}\partial_t \mathbf R_T[\mu](Y_t = 0)|_{t=0} = \int_0^\infty \Phi[\mu](t) \, \mathrm dt = m_\mu-E_\mu,
	\end{equation*}
	where the last equality (which also ensures that $\rho_\mu$ defined in \eqref{Equation: intensity and service time disitrbution for Gamma(mu)} is a probability density) can be proved by elementary means, see the proof of \cite[Theorem 4.1]{HinrichsPolzer.2025}.
\end{proof}

We will now identify $\mathbf R_T[\nu_\alpha^\pm]$, $\mathbf R_T[\nu_\alpha]$ for the spectral measures $\nu_\alpha^\pm$, $\nu_\alpha$ of the Hamiltonians $H_\alpha^\pm$, $H_\alpha(0)$ with respect to $\Omega$ as the distribution of $\mathcal X_{|T} \coloneqq (\mathcal X_t)_{0\leq t \leq T}$ under $\mathbf Q_{\alpha, T}^\pm$ and under $\hatQ$, respectively. Let
\begin{equation*}
	\label{Equation: Projection onto interval component}
	\Pi: \mathbf N_{\operatorname{f}}(\mathcal I) \to \mathbf N_{\operatorname{f}}(\mathcal J), \quad [\Pi(\xi)](A) \coloneqq \xi(A \times (0, \infty))
\end{equation*}
denote the projection onto the $(s, t)$ component, such that in particular $\mathcal X = \mathcal Y \circ \Pi$ on $\mathbf N_{\operatorname{f}}(\mathcal I)$. As we will see in the proof of Proposition \ref{Proposition: Renewal transform Van Hove} below, for the case of the van Hove Hamiltonian the marginal $\mathbf Q_{\alpha, T}^\pm \circ \Pi^{-1}$ coincides with the measure $\Gamma_T[\nu_\alpha^\pm]$, that is $\Gamma_T[\nu_\alpha^\pm]$ is obtained from $\mathbf Q_{\alpha, T}^\pm$ by disregarding the marks. By \eqref{Equation: Finite volume renewal transform in terms of point process}, this directly yields $\mathbf R_T[\nu_\alpha^\pm] = \mathbf Q_{\alpha, T}^\pm \circ \mathcal X_{|T}^{-1}$. More interesting, however, is the case of $H_\alpha(0)$. While we will show here that the corresponding identity $\mathbf R_T[\nu_\alpha] = \hatQ \circ \mathcal X_{|T}^{-1}$ remains true, in general we do not expect $\hatQ \circ \Pi^{-1}$ and $\Gamma_T[\nu_\alpha]$ to coincide: for the corresponding point processes in the (non-regular) Fröhlich model, one can show that the density of intervals at strong coupling is approximately twice as large under $\hatQ$ as under $\Gamma_T[\nu_\alpha]$, see \cite[Example 4.9]{HinrichsPolzer.2025}. In other words, $\Gamma_T[\nu_\alpha]$ and $\hatQ$ only lead to the same distribution of active and dormant periods (overlapped and non-overlapped by an interval of the point process respectively), while we expect the distributions of the collection of intervals constituting an active period to differ under both measures. 

We define the functions $g^\pm :[0, \infty) \to (0, \infty)$  by
\begin{equation}
	\label{Equation: Definition of g+-}
	g^+(t) \coloneqq w(t, 0) = 	\kappa^+(t, (0, \infty)), \quad g^-(t) \coloneqq \int_{\R^d} |v(k)|^2 e^{-(\omega(k) +
		|k|^2/2)t} \, \mathrm dk
\end{equation}
for all $t\geq 0$, recall \eqref{Equation: Definition of w and kernel}. Notice that \eqref{Equation: Definition of w and kernel} together with
\begin{equation*}
	\mathbb E\big[e^{-u^2 |X_{0, t}|^2/2}\big] = \frac{1}{(1 + u^2t)^{d/2}}, \quad \mathbb E\big[e^{ \mathrm i k \cdot X_{0, t}}\big] = e^{-t|k|^2/2 }
\end{equation*}
for every $u> 0$, $k\in \R^d$ and $t\geq 0$ implies that for all $t\geq 0$
\begin{equation}
	\label{Equation: Total mass kappa-}
	\kappa^-(t, (0, \infty)) = \int_{(0, \infty)} \mathbb E\big[e^{-u^2 |X_{0, t}|^2/2}\big] \, \kappa^+(t, \mathrm du) = g^-(t).
\end{equation}

\begin{prop}
	\label{Proposition: Renewal transform Van Hove}
	Let $\nu_\alpha^\pm$ denote the spectral measure of $H_\alpha^\pm$ with respect to $\Omega$. Then
	\begin{equation*}
	\mathbf R_T[\nu_\alpha^\pm] = \mathbf Q_{\alpha, T}^\pm \circ  \mathcal X_{|T}^{-1}.
	\end{equation*}
\end{prop}

\begin{proof}
	Since
	\begin{equation*}
		g^+(t) = \kappa^+(t, (0, \infty)),
	\end{equation*}
	the mapping theorem for Poisson point processes implies that $ \mathbf Q_{\alpha, T}^+ \circ \Pi^{-1}$ is the law of a Poisson point process with intensity measure
	\begin{equation*}
		\alpha g^+(t-s) \1_{\{ 0 < s < t<T\}} \, \mathrm ds \mathrm dt.
	\end{equation*}
	On the other hand, the Feynman--Kac formula (choose $\mathcal H= \C$, $A=0$, $B=1$ in \cite[Proposition 5.3]{HinrichsPolzer.2025}) implies that
	\begin{equation*}
		\langle \Omega, e^{-T H^+_\alpha} \Omega \rangle = \exp\Big( \alpha \int_0^T \mathrm ds \int_s^T \mathrm dt \, g^+(t-s)   \Big).
	\end{equation*}
	We hence have
	\begin{equation}
		\label{Equation: Characterization of q for VH}
		\Phi[\nu_\alpha^+](T) = \partial_T^2 \log \langle \Omega, e^{-T H^+_\alpha} \Omega \rangle = \alpha \partial_T \int_0^T g^+(T-s)  \mathrm ds = \alpha g^+(T)
	\end{equation}
	by the Reynolds transport theorem. We hence have $\Gamma_T[\nu_\alpha^+] = \mathbf Q_{\alpha, T}^+ \circ \Pi^{-1}$ yielding $\mathbf R_T[\nu_\alpha^+] = \mathbf Q_{\alpha, T}^+ \circ \mathcal X_{|T}^{-1}$ by \eqref{Equation: Finite volume renewal transform in terms of point process}.
	Using \eqref{Equation: Total mass kappa-}, the equality $\mathbf R_T[\nu_\alpha^-] = \mathbf Q_{\alpha, T}^- \circ \mathcal X_{|T}^{-1}$ follows in the same manner.
\end{proof}

After replacing $\mathbf Q_{\alpha, T}^\pm$ with $\hatQ$, we get a corresponding expression for the finite-volume renewal transform of the spectral measure $\nu_\alpha$ of $H_\alpha(0)$ with respect to $\Omega$.

\begin{prop}
	\label{Proposition: renewal transform polaron}
	Let $\nu_{\alpha}$ denote the spectral measure of $H_\alpha(0)$ with respect to $\Omega$. Then
	\begin{equation*}
		\mathbf R_T[\nu_{\alpha}] = \widehat{\mathbf Q}_{\alpha, T} \circ \mathcal X_{|T}^{-1}.
	\end{equation*}
\end{prop}

\begin{proof}
	While this follows from \cite[Proposition 5, Proposition 7]{Pol26}, we will give the full proof for the convenience of the reader.
	By expanding the exponential in the Feynman--Kac formula \eqref{Equation: FK formula} into a series and interchanging the order of integration, we have
	\begin{align}
		\label{Equation: point process representation of partition function}
		Z_{\alpha, T} \coloneqq \langle \Omega, e^{-T H_\alpha(0)} \Omega \rangle &= \mathbb E \Big[ \operatorname{exp}\Big(\frac{\alpha}{2}\int_{[0, T]^2} w(|t-s|, X_{s, t}) \, \mathrm ds \mathrm dt   \Big)  \Big] \nonumber  \\
		&=  \mathbb E \Big[ \operatorname{exp}\Big(\frac{\alpha}{2}\int_{[0, T]^2} \mathrm ds \mathrm dt \int_{(0, \infty)} \kappa^+(|t-s|, \mathrm du) \, e^{-u^2 |X_{s, t}|^2/2 }  \Big)  \Big] \nonumber  \\
		&=\sum_{N=0}^\infty \frac{1}{N!} \int_{\mathcal I^N} \bigotimes_{i=1}^{N} \mu_{\alpha, T}^+(\mathrm ds_i \mathrm dt_i \mathrm du_i) \, \mathbb E\Big[\prod_{i=1}^N e^{-u_i^2 |X_{s_i, t_i}|^2/2} \Big] \nonumber  \\
		&= e^{ \mu_{\alpha, T}^+(\mathcal I)} \mathbf E_{\alpha, T}^+[\phi]
	\end{align} 	
	where $\mu_{\alpha, T}^+$ denotes the intensity measure of $\mathbf Q_{\alpha, T}^+$ defined in \eqref{Equation: intensity measure of Qplus}.
	Let $\mathbf Q_\alpha^+$ denote the law of a Poisson point process with intensity measure
	\begin{equation*}
		\mu_{\alpha}^+(\mathrm ds \mathrm dt \mathrm du) \coloneqq \alpha \1_{\{0<s<t\}} \mathrm ds \mathrm dt \, \kappa^+(t-s, \mathrm du)
	\end{equation*}
	such that
	\begin{equation*}
		\mathbf Q_{\alpha, T}^+ = \mathbf Q_{\alpha}^+( \pi_{0, T} \in \, \cdot \,) = \mathbf Q_{\alpha}^+( \pi_{0, T} \in \, \cdot \, | \mathcal X_T = 0)
	\end{equation*}
	where the second equality follows from the independence of $\mathcal X_T$ and $\pi_{0, T}$ under $\mathbf Q_\alpha^+$.
	We might write the total mass of $\mu_{\alpha, T}^+$ as
	\begin{equation*}
		\mu_{\alpha, T}^+(\mathcal I) = \alpha \int_0^T \mathrm ds \int_{s}^T \mathrm dt \, g^+(t-s) = T \beta(\alpha) - \alpha \int_0^T \mathrm ds \int_T^\infty \mathrm dt \ g^+(t-s) 
	\end{equation*}
	where
	\begin{equation*}
		\beta(\alpha) \coloneqq \alpha \int_0^\infty g^+(t) \, \mathrm dt = \alpha \| v/\sqrt{\omega}\|_{L^2}^2.
	\end{equation*}
	Using that under $\mathbf Q_\alpha^+$
	\begin{equation*}
		N_T \sim \operatorname{Poi}\Big( \alpha \int_0^T \mathrm ds \int_T^\infty \mathrm dt \ g^+(t-s)  \Big)
	\end{equation*}
	we hence have
	\begin{equation*}
		e^{\mu^+_{\alpha, T}(\mathcal I)} = e^{\beta(\alpha) T} \mathbf Q_{\alpha}^+(\mathcal X_T = 0)
	\end{equation*}
	such that we obtain with \eqref{Equation: point process representation of partition function}
	\begin{equation}
		\label{Equation: point process representation2 of partition function}
		Z_{\alpha, T} = e^{\beta(\alpha) T} \mathbf Q_{\alpha}^+(\mathcal X_T = 0)\mathbf E_{\alpha, T}^+[\phi].
	\end{equation}
	Now, let $0 = t_0 < t_1 < \hdots < t_n < t_{n+1} = T$. By the restriction theorem and the mapping theorem for Poisson point processes, $\pi_{0, t_1}, \pi_{t_1, t_2}, \hdots, \pi_{t_{n-1}, t_n}, \pi_{t_n, T}$ are under $\mathbf Q_{\alpha, T}^+$ independent with 
	\begin{equation*}
		\theta_{t_i} \pi_{t_i, t_{i+1}} \sim \mathbf Q_{\alpha, t_{i+1} - t_i}^+.
	\end{equation*}
	Since $\phi \circ \theta_t = \phi$ for every $t\geq 0$, we might hence write
	\begin{equation}
		\label{Equation: product of Ev of phi is expected value of product} 
		\prod_{i=0}^n \mathbf E^+_{\alpha, t_{i+1} - t_{i}}[\phi] = \mathbf E_{\alpha, T}^+\Big[ \prod_{i=0}^n \phi \circ \pi_{t_i, t_{i+1}}\Big].
	\end{equation}
	On the event $\{\mathcal X_{t_1} = \hdots = \mathcal X_{t_n}= 0\}$ we have
	\begin{equation*}
		\phi \circ \pi_{0, T} = \prod_{i=0}^n \phi \circ \pi_{t_i, t_{i+1}}
	\end{equation*}
	by independence of Brownian increments. Using that $(\pi_{0, t_1}, \pi_{t_1, t_2}, \hdots, \pi_{t_{n-1}, t_n}, \pi_{t_n, T})$ is under $\mathbf Q_{\alpha, T}^+$ independent of the event $\{\mathcal X_{t_1} = \hdots = \mathcal X_{t_n} = 0\}$
	we hence obtain from \eqref{Equation: product of Ev of phi is expected value of product} 
	\begin{align}
		\label{Equation: product of ev of phi}
		\prod_{i=0}^n \mathbf E^+_{\alpha, t_{i+1} - t_{i}}[\phi] &= \mathbf E_{\alpha, T}^+\Big[ \prod_{i=0}^n \phi \circ \pi_{t_i, t_{i+1}}  \big| \mathcal X_{t_1} = \hdots = \mathcal X_{t_n} = 0 \Big] \nonumber \\
		&= \mathbf E_{\alpha}^+[\phi \circ \pi_{0, T}|\mathcal X_{t_1} = \hdots = \mathcal X_{t_n} = \mathcal X_T = 0]
	\end{align}
	Similarly, if we define
	\begin{equation*}
		A_{0} \coloneqq \{\xi \in \mathbf N(\mathcal I) :\, \xi\big((-\infty, t_{1}] \times (t_{1}, \infty) \times (0, \infty) \big) = 0 \}
	\end{equation*}
	and denote for $i=1, \hdots, n$ by
	\begin{equation*}
		A_{i} \coloneqq \{\xi \in \mathbf N(\mathcal I) :\, \xi\big((t_i, t_{i+1}] \times (t_{i+1}, \infty) \times (0, \infty) \big) = 0 \}
	\end{equation*}
	the event that there exists no marked interval $(s, t, u)$ with a left endpoint in $(t_i, t_{i+1}]$ that overlaps $t_{i+1}$ then $A_0, \hdots, A_n$ are independent under $\mathbf Q_\alpha^+$ and we have $ \mathbf Q_{\alpha}^+(\mathcal X_{t_{i+1} - t_i} = 0 ) = \mathbf Q_\alpha^+(A_i)$ as well as
	\begin{equation*}
		\bigcap_{i=0}^n A_{i} = \{\mathcal X_{t_1} = \hdots = \mathcal X_{t_n} = \mathcal X_T = 0\}
	\end{equation*}
	such that
	\begin{equation}
		\label{Equation: product of probabilities to be dormant}
		 \prod_{i=0}^n \mathbf Q_{\alpha}^+(\mathcal X_{t_{i+1} - t_i} = 0 ) = \prod_{i=0}^n \mathbf Q_{\alpha}^+(A_{i}) = \mathbf Q_{\alpha}^+\Big(\bigcap_{i=0}^n A_{i} \Big) =  \mathbf Q_{\alpha}^+(\mathcal X_{t_1} = \hdots = \mathcal X_{t_n} = \mathcal X_T = 0).
	\end{equation}
	Combining \eqref{Equation: point process representation2 of partition function} with \eqref{Equation: product of ev of phi} and \eqref{Equation: product of probabilities to be dormant} yields
	\begin{align*}
		\prod_{i=0}^n  Z_{\alpha, t_{i+1} - t_i} &= \prod_{i=0}^n e^{\beta(\alpha)(t_{i+1} - t_i)} \mathbf Q_{\alpha}^+(\mathcal X_{t_{i+1} - t_i} = 0) \mathbf E^+_{\alpha, t_{i+1} - t_{i}}[\phi] \\
		&= e^{\beta(\alpha)T} \mathbf E_{\alpha}^+[\phi \circ \pi_{0, T} \1_{\{\mathcal X_{t_1} = \hdots = \mathcal X_{t_n} = \mathcal X_T = 0\}}]
	\end{align*}
	such that we obtain with \eqref{Equation: fidis of finite volume renewal transform}
	\begin{align*}
		\mathbf R_T[\nu_\alpha](Y_{t_1} = \hdots = Y_{t_n} = 0)  = \frac{1}{Z_{\alpha, T}}\prod_{i=0}^n Z_{\alpha, t_{i+1} - t_i} &= \frac{\mathbf E_{\alpha}^+[\phi\circ \pi_{0, T} \1_{\{\mathcal X_{t_1} = \hdots = \mathcal X_{t_n} = \mathcal X_T = 0\}}]}{\mathbf E_{\alpha}^+[\phi\circ \pi_{0, T} \1_{\{\mathcal X_T = 0\}} ]} \\
		&= \frac{\mathbf E_{\alpha, T}^+[\phi  \1_{\{\mathcal X_{t_1} = \hdots = \mathcal X_{t_n} = 0\}}]}{\mathbf E_{\alpha, T}^+[\phi]}\\
		&= \hatQ(\mathcal X_{t_1} = \hdots = \mathcal X_{t_n} = 0).
	\end{align*}
	The distribution of $\mathcal X_{|T}$ under $\hatQ$ hence coincides on an intersection-stable generator with $\mathbf R_T[\nu_\alpha]$ which implies the statement.
\end{proof}

\begin{cor}
	\label{Corollary: GS for regular Hamiltonian at zero momentum}
	$H_\alpha(0)$ has a ground state.
\end{cor}

\begin{proof}
	By a well-known application of Perron--Frobenius theory (see e.g.\ \cite[Appendix A]{Pol26}), we have $E_\alpha = \inf \operatorname{supp}(\nu_\alpha)$ such that Proposition \ref{Proposition: renewal transform polaron}, \eqref{Eqaution: mass of E in terms of renewal transform} and Proposition \ref{Propostion: First bounds on Qhat} imply
	\begin{equation}
		\label{Equation: atom of spectral measure in gse}
		\nu_{\alpha}(\{E_\alpha\}) = \lim_{T\to \infty} \hatQ(\mathcal X_{T/2} = 0) \geq \lim_{T\to \infty} \mathbf Q^+_{\alpha, T}(\mathcal X_{T/2} = 0) = \operatorname{exp}(-\alpha \|v/\omega \|^2)
	\end{equation}
	where the last equality can be either shown by explicitly calculating the ground state of $H_\alpha^+$ and applying Proposition \ref{Proposition: Renewal transform Van Hove}, or by a direct calculation: we have for every $T>0$
	\begin{equation}
		\label{Equation: integral over w}
		\int_0^{T/2} \mathrm ds \int_{T/2}^{T} \mathrm dt g^+(t-s) = \int_{0}^{T/2} \mathrm d u \int_u^{T/2+u} \mathrm d\tau g^+(\tau) =\int_0^{T/2} \mathrm d\tau \, \tau g^+(\tau) + \int_{T/2}^{T} \mathrm d\tau \, (T - \tau) g^+(\tau)
	\end{equation}
	and hence
	\begin{align*}
		\lim_{T \to \infty} \mathbf Q^+_{\alpha, T}(\mathcal X_{T/2} = 0) &= \lim_{T \to \infty} \operatorname{exp}\Big(- \alpha \int_0^{T/2} \mathrm ds \int_{T/2}^{T} \mathrm dt \,  g^+(t-s) \Big) \\
		&= \operatorname{exp}\Big(- \alpha \int_0^\infty \mathrm d\tau \, \tau g^+(\tau) \Big) = \operatorname{exp}(-\alpha \|v/\omega\|^2).
	\end{align*}
	Hence $\nu_{\alpha}(\{E_\alpha\})>0$ and $H_\alpha(0)$ has a ground state.
\end{proof}

Proposition \ref{Proposition: renewal transform polaron} in particular allows us to express the ground state energy and vacuum overlap in terms of the distribution of $\mathcal X$ under $\hatQ$. 

\begin{prop} 
	\label{Proposition: GSE in terms of point process}
	We have
	\begin{equation}
		\label{Equation: vacuum overlap as infimum}
		|\langle \phi_\alpha, \Omega \rangle |^2 = \lim_{T \to \infty} \hatQ(\mathcal X_{T/2} = 0) = \inf_{T>0} \hatQ(\mathcal X_{T/2} = 0)
	\end{equation}
	as well as
	\begin{equation}
		\label{Equation: GSE as infimum}
		E_\alpha = \lim_{T\to \infty} \partial_{t} \widehat{\mathbf Q}_{\alpha, T}(\mathcal X_t = 0) \big|_{t=0} = \inf_{T>0} \partial_{t} \widehat{\mathbf Q}_{\alpha, T}(\mathcal X_t = 0) \big|_{t=0}.
	\end{equation}
\end{prop}

\begin{proof}
	By \eqref{Equation: atom of spectral measure in gse}, we have
	\begin{equation}
		\label{Equation: Ground state overlap in terms of point process}
		|\langle \phi_\alpha, \Omega \rangle |^2 = \nu_\alpha(\{E_\alpha\}) = \lim_{T \to \infty} \hatQ(\mathcal X_{T/2} = 0).
	\end{equation}
	By \cite[Corollary 4.6]{HinrichsPolzer.2025} we have for every $0 \leq T_1 \leq T_2$
	\begin{equation*}
		\widehat{\mathbf Q}_{\alpha, T_1}(\mathcal X_{T_1/2} = 0) \geq 	\widehat{\mathbf Q}_{\alpha, T_2}(\mathcal X_{T_1/2} = 0) \geq \widehat{\mathbf Q}_{\alpha, T_2}(\mathcal X_{T_2/2} = 0)
	\end{equation*}
	and hence $T \mapsto \hatQ(\mathcal X_{T/2} = 0)$ is decreasing such that \eqref{Equation: vacuum overlap as infimum} follows from \eqref{Equation: Ground state overlap in terms of point process}. As $\nu_\alpha$ has mean
	\begin{equation*}
		\int_{\R} x \nu_\alpha(\mathrm dx) = \big\langle \Omega, H_\alpha(0) \Omega \big\rangle = 0
	\end{equation*}
	we have with Propositions \ref{Proposition: GSE in terms of renewal transform} and \ref{Proposition: renewal transform polaron}
	\begin{equation}
		\label{Equation: Ground state energy in terms of point process2}
		E_\alpha = \lim_{T\to \infty} \partial_{t} \widehat{\mathbf Q}_{\alpha, T}(\mathcal X_t = 0) \big|_{t=0}.
	\end{equation}
	By \cite[Corollary 4.6]{HinrichsPolzer.2025} (or by applying Propositions \ref{Propostion: FKG for Qhat} and \ref{Proposition: split Q in two parts by conditioning}) we have for every $0< t < T_1 < T_2$
	\begin{equation*}
		\widehat{\mathbf Q}_{\alpha, T_2}(\mathcal X_t = 0) \leq  \widehat{\mathbf Q}_{\alpha, T_1}(\mathcal X_t = 0)
	\end{equation*}
	such that 
	\begin{equation*}
		\partial_{t} \widehat{\mathbf Q}_{\alpha, T_2}(\mathcal X_t = 0) \big|_{t=0} = \lim_{t\downarrow 0} \frac{\widehat{\mathbf Q}_{\alpha, T_2}(\mathcal X_t = 0) - 1}{t} \leq \lim_{t\downarrow 0} \frac{\widehat{\mathbf Q}_{\alpha, T_1}(\mathcal X_t = 0) - 1}{t} = \partial_{t} \widehat{\mathbf Q}_{\alpha, T_1}(\mathcal X_t = 0) \big|_{t=0}.
	\end{equation*}
	Hence, $T\mapsto \partial_{t} \widehat{\mathbf Q}_{\alpha, T}(\mathcal X_t = 0) \big|_{t=0}$ is decreasing such that \eqref{Equation: GSE as infimum} follows from \eqref{Equation: Ground state energy in terms of point process2}.
\end{proof}
In order to deduce the strong-coupling asymptotics of the ground state energy and vacuum overlap from Proposition \ref{Proposition: GSE in terms of point process}, we will use the estimate
\begin{equation}
	\label{Equation: Sandwhich renewal transforms}
	 \mathbf Q_{(1-\varepsilon)\alpha, T}^+  \preceq_{\operatorname{RT}} \widehat{\mathbf Q}_{\alpha, T}  \preceq_{\operatorname{RT}}\mathbf Q_{\alpha, T}^+.
\end{equation}
which we already stated in Section \ref{Section: idea of proof} above. Notice that the upper bound in \eqref{Equation: Sandwhich renewal transforms} follows directly from Proposition \ref{Propostion: First bounds on Qhat}. In order to show the lower bound, let us define for $\xi \in \mathbf N_{\operatorname{f}}(\mathcal I)$ and $s, t\geq 0$
\begin{equation*}
	\sigma_{s, t}^2(\xi) \coloneqq d^{-1}\mathbb E_\xi[ |X_{s, t}|^2  ]
\end{equation*}
such that in particular $\sigma_{T}^2(\xi) = \sigma_{0, T}^2(\xi)$. We start by noticing that $\xi \mapsto \sigma_{s, t}^2(\xi)$ is decreasing.

\begin{lemma}
	\label{Lemma: sigma2 decreasing}
	For every $s, t\geq 0$ the function $\xi \mapsto \sigma_{s, t}^2(\xi)$ is decreasing.
\end{lemma}

\begin{proof}
	As $\R^d \to [0, \infty), \, x\mapsto |x|^2$ is quasi-convex, this follows directly from Lemma \ref{Lemma: Expected value of qc function decreasing in xi}. 
\end{proof}

\begin{prop}
	\label{Propostion: Upper bound on expected value of sigmast}	
	For every $T>0$ we have
	\begin{equation*}
		\lim_{\alpha \to \infty} \sup_{t\in [0, T]} \widehat{\mathbf E}_{\alpha, t}[\sigma_{t}^2] = 0, \quad \lim_{\alpha \to \infty} \sup_{s, t\in [0, T]} \hatEQ[\sigma_{s, t}^2] = 0.
	\end{equation*}
\end{prop}

\begin{proof}
	For $t\geq 0$ and $x\in \R^d$ define
	\begin{equation*}
		f(t, x) \coloneqq    \int_{(0, \infty)}\kappa^+(t, \mathrm du) \, u^2 e^{-u^2|x|^2/2}.
	\end{equation*}
	We have for $x \neq 0$
	\begin{align}
		\label{Equation: Second moment of kappa}
		f(t, x) &= -\frac{1}{|x|} \partial_{|x|} 	\int_{(0, \infty)}\kappa^+(t, \mathrm du) \, e^{-u^2 |x|^2/2} = -\frac{1}{|x|} \partial_{|x|} \int_{\R^d} |v(k)|^2 e^{-\omega(k)t} e^{\mathrm i k_1 |x| }  \, \mathrm dk \nonumber \\
		&= \int_{\R^d} k_1^2 |v(k)|^2 e^{-\omega(k)t} \operatorname{sinc}(k_1 |x|)  \, \mathrm dk.
	\end{align}
	Taking the limit $x\to 0$ in \eqref{Equation: Second moment of kappa} in particular yields with the monotone convergence theorem and the dominated convergence theorem 
	\begin{equation}
		\label{Equation: second moment of kappa}
			\int_{(0, \infty)} u^2\kappa^+(t, \mathrm du) = \frac{1}{d}\int_{\R^d} |k|^2 |v(k)|^2 e^{-\omega(k)t} \, \mathrm dk.
	\end{equation}	
	As $f$ is continuous and strictly positive we have
	\begin{equation*}
		c \coloneqq \tfrac{1}{2} \inf_{t\in [0, 1], |x| \leq 1} f(t, x) >0.
	\end{equation*}
	Now fix some $T>0$ and $\varepsilon \in (0, T)$. As
	\begin{equation*}
		\partial_{|x|} w(t, x) = -|x| f(t, x)
	\end{equation*}
	we find that $w(t, x) + c|x|^2$ is for every $t\in [0, 1]$ decreasing in $ |x| \in [0, 1]$. As $w$ is bounded, continuous and as $w(t, \cdot )$ is quasi-concave for every $t\geq 0$ we hence obtain with \cite[Theorem 2.11]{BetzSchmidtSellke.2025a} that there exists a constant $C_\varepsilon >0$ such that for all $t\geq \varepsilon$ 
	\begin{equation}
		\label{Equation: finite volume bound on mean square displacement}
		\widehat{\mathbb E}_{\alpha, t}[|X_{0, t}|^2] \leq C_\varepsilon \Big( t \log(\alpha)^3 \alpha^{-1} + \log(\alpha)^{3/2} \alpha^{-1/2} \Big)
	\end{equation}
	for all sufficiently large $\alpha$.
	Hence, by \eqref{Equation: path measure in terms of point process}, there exists some $\alpha_0>0$ such that
	\begin{equation*}
		 \widehat{\mathbf E}_{\alpha, t}[\sigma_t^2] = d^{-1} \widehat{\mathbb E}_{\alpha, t}[|X_{0, t}|^2]< \varepsilon
	\end{equation*}
	for all $\alpha \geq \alpha_0$ and $t\in [\varepsilon, T]$, whereas $\widehat{\mathbf E}_{\alpha, t}[\sigma_{t}^2] \leq \sigma_t^2(0) = t < \varepsilon$ holds for all $t\in [0, \varepsilon)$ by Lemma \ref{Lemma: sigma2 decreasing}. By Lemma \ref{Lemma: sigma2 decreasing} and Propositions \ref{Propostion: FKG for Qhat} and \ref{Proposition: split Q in two parts by conditioning} we additionally have
	\begin{equation*}
		\hatEQ[\sigma_{s, t}^2] \leq \hatEQ[\sigma_{s, t}^2|\mathcal X_s = \mathcal X_t = 0] =  \widehat{\mathbf E}_{\alpha, t-s}[\sigma_{t-s}^2] < \varepsilon
	\end{equation*}
	for all $\alpha\geq \alpha_0$ and $s, t\in [0, T]$ with $s\leq t$.
\end{proof}

\begin{prop}
	\label{Proposition: lower bound expected value w}
	For every $\varepsilon\in (0, 1)$ and $T>0$ there exists some $\alpha_0>0$ such that for all $\alpha \geq \alpha_0$ and $s, t \in [0, T]$ with $s\leq t$
	\begin{align*}
		\widehat{\mathbb E}_{\alpha, t}[w(t, X_{0, t})] \geq (1- \varepsilon) w(t, 0), \quad \widehat{\mathbb E}_{\alpha, T}[w(t-s, X_{s, t})] \geq (1- \varepsilon) w(t-s, 0).
	\end{align*}
\end{prop}

\begin{proof}
	For $s, t\geq 0$ let
	\begin{equation*}
		f(s, t) \coloneqq \mathbb E[w(s, X_{0, t})] = \int_{(0, \infty)} \kappa^+(s, \mathrm du) \, \mathbb E[e^{-u^2|X_{0, t}|^2/2}] = \int_{(0, \infty)} \kappa^+(s, \mathrm du) \, (1 + tu^2)^{-d/2}.
	\end{equation*}
	We start by noticing that
	\begin{align*}
		f(s, t)  = \int_{\R^d} |v(k)|^2 e^{-\omega(k)s} \mathbb E[e^{\mathrm i k\cdot X_{0, t}}] \, \mathrm dk = \int_{\R^d} |v(k)|^2 e^{-\omega(k)s} e^{-|k|^2 t/2} \, \mathrm dk
	\end{align*}
	is continuous and decreasing in both $s$ and $t$. By uniform continuity of $f$ on compact sets, there exists some $\delta>0$ such that for all $t\in [0, \delta]$
	\begin{equation*}
		\sup_{s\in [0, T]} |f(s, t) - w(s, 0)| < \varepsilon w(T, 0)
	\end{equation*}
	such that
	\begin{equation*}
		f(s, t) \geq w(s, 0) - \varepsilon w(T, 0) \geq (1- \varepsilon) w(s, 0)
	\end{equation*}
	for all $s\in [0, T]$ and $t\in [0, \delta]$. By Proposition \ref{Propostion: Upper bound on expected value of sigmast} there exists some $\alpha_0>0$ such that for all $\alpha\geq \alpha_0$ and $s, t \in [0, T]$ with $s\leq t$
	\begin{equation*}
		\widehat{\mathbf E}_{\alpha, t}[\sigma_{t}^2] < \delta, \quad \quad \widehat{\mathbf E}_{\alpha, T}[\sigma_{s, t}^2] < \delta.
	\end{equation*}
	Using \eqref{Equation: path measure in terms of point process} and Jensen's inequality, we hence obtain
	\begin{align*}
		\widehat{\mathbb E}_{\alpha,T}[w(t-s, X_{s, t})] &= \int_{(0, \infty)}\kappa^+(t-s, \mathrm du)\, \widehat{\mathbb E}_{\alpha,T}[e^{-u^2|X_{s,t}|^2/2}]\\
		&= \int_{(0, \infty)}\kappa^+(t-s, \mathrm du)\, \hatEQ\bigg[\frac{1}{(1+ \sigma_{s, t}^2 u^2)^{d/2}} \bigg] \\
		&\geq \int_{(0, \infty)}\kappa^+(t-s, \mathrm du)\, \frac{1}{(1+  \hatEQ[\sigma_{s, t}^2] u^2)^{d/2}} \\
		&= f(t-s, \hatEQ[\sigma_{s, t}^2]) \geq (1-\varepsilon) w(t-s, 0)
	\end{align*}
	for all $\alpha\geq \alpha_0$ and $s, t \in [0, T]$ with $s\leq t$. The same argument yields $\widehat{\mathbb E}_{\alpha, t}[w(t, X_{0, t})] \geq (1-\varepsilon)w(t, 0)$ for all $\alpha \geq \alpha_0$ and $t\in [0, T]$. 
\end{proof}

\begin{prop}
	\label{Proposition: Lower bound for Renewal transform}
	For every $\varepsilon\in (0, 1)$ and $T>0$ there exists some $\alpha_0$ such that for all $\alpha \geq \alpha_0$
		\begin{equation*}
		\widehat{\mathbf Q}_{\alpha, T} \succeq_{\operatorname{RT}}  \mathbf Q_{(1-\varepsilon)\alpha, T}^+.
	\end{equation*}
\end{prop}

\begin{proof}
	By Propositions \ref{Proposition: Renewal transform Van Hove} and \ref{Proposition: renewal transform polaron}, the statement is equivalent to showing 	that for every $\varepsilon\in (0, 1)$ and $T>0$ there exists some $\alpha_0$ such that for all $\alpha \geq \alpha_0$
	\begin{equation*}
		\mathbf R_T[\nu_{\alpha}] \succeq \mathbf R_T[\nu_{(1-\varepsilon)\alpha}^+].
	\end{equation*}
	We write
	\begin{equation*}
		W_{\alpha, T} \coloneqq \alpha \int_0^T \mathrm ds \int_s^T \mathrm dt \, w(t-s, X_{s, t})
	\end{equation*}
	such that we obtain with \eqref{Equation: FK formula}
	\begin{equation*}
		\Phi[\nu_\alpha](T) = \partial_T^2 \log Z_{\alpha, T} \quad \text { where } \quad  Z_{\alpha, T} = \mathbb E[e^{W_{\alpha, T}(X)}].
	\end{equation*}
	By the Reynolds transport theorem, we have
	\begin{align*}
		\partial_T \log Z_{\alpha, T} = \frac{1}{Z_{\alpha, T}}\mathbb E[(\partial_T W_{\alpha, T}(X)) e^{W_{\alpha, T}(X)}] = \widehat{\mathbb E}_{\alpha, T}\Big[\alpha \int_0^T w(T-s, X_{s, T})\, \mathrm ds \Big] = \widehat{\mathbb E}_{\alpha, T}\Big[\alpha \int_0^T w(s, X_{0, s})\, \mathrm ds \Big]
	\end{align*}
	where we used time reversibility of Brownian motion for the last equality. Differentiating a second time with respect to $T$ yields
	\begin{align*}
		\Phi[\nu_\alpha](T) = \alpha &\widehat{\mathbb E}_{\alpha, T}[w(T, X_{0, T})] + \frac{\alpha^2}{Z_{\alpha, T}} \mathbb E\bigg[\Big(\int_0^T w(s, X_{0, s}) \mathrm ds \Big)\cdot \Big(\int_0^T w(T-s, X_{s, T})\, \mathrm ds \Big)e^{W_{\alpha, T}}  \bigg] \\
		&- \frac{\alpha^2}{Z_{\alpha, T}^2} \mathbb E\bigg[\Big(\int_0^T w(s, X_{0, s})\, \mathrm ds \Big)  e^{W_{\alpha, T}}  \bigg] \cdot \mathbb E\bigg[\Big(\int_0^T w(T-s, X_{s, T})\, \mathrm ds \Big)  e^{W_{\alpha, T}}  \bigg]
	\end{align*}
	that is
	\begin{equation*}
		\Phi[\nu_\alpha](T) = \alpha \widehat{\mathbb E}_{\alpha, T}[w(T, X_{0, T})] + \alpha^2 \int_0^T \mathrm ds \int_0^T \mathrm dt \,  \widehat{\operatorname{Cov}}_{\alpha, T}\big[w(s, X_{0, s}), w(T-t, X_{t, T})\big]
	\end{equation*}
	where the covariance $\widehat{\operatorname{Cov}}_{\alpha, T}$ is taken with respect to $\widehat{\mathbb P}_{\alpha, T}$. With Theorem \ref{FKG-Gaussian correlation inequality}, we hence obtain
	\begin{equation*}
		\Phi[\nu_\alpha](T) \geq \alpha \widehat{\mathbb E}_{\alpha, T}[w(T, X_{0, T})].
	\end{equation*}
	By Proposition \ref{Proposition: lower bound expected value w} there exists for every $\varepsilon\in (0, 1)$ and $T>0$ some $\alpha_0>0$ such that for all $\alpha \geq \alpha_0$ and $t\in [0, T]$
	\begin{equation*}
		\Phi[\nu_\alpha](t) \geq \alpha (1- \varepsilon) w(t, 0) = \Phi[\nu_{(1-\varepsilon)\alpha}^+](t)
	\end{equation*}
	where the last equality follows from \eqref{Equation: Characterization of q for VH}, such that $\Gamma_T[\nu_\alpha] \succeq \Gamma_T[\nu_{(1-\varepsilon)\alpha}^+]$ which yields $\mathbf R_T[\nu_{\alpha}] \succeq \mathbf R_T[\nu_{(1-\varepsilon)\alpha}^+]$ by \eqref{Equation: Finite volume renewal transform in terms of point process}.
\end{proof}

Before finally coming to the proof of Theorem \ref{Theorem: strong-coupling asymptotics of vacuum overlap}, we will give an alternative derivation of the strong-coupling asymptotics of the ground state energy which had already been determined in \cite{MS22}.

\begin{prop}
	\label{Proposition: Large coupling asymptotics of GSE}
	We have
	\begin{equation*}
		\lim_{\alpha \to \infty} \frac{E_\alpha}{\alpha} = - \|v/\sqrt{\omega}\|^2.
	\end{equation*}
\end{prop}

\begin{proof}
	By Propositions \ref{Propostion: First bounds on Qhat} and \ref{Proposition: GSE in terms of point process} we have
	\begin{equation*}
		E_\alpha = \lim_{T\to \infty} \lim_{t \downarrow 0} t^{-1}\big(\widehat{\mathbf Q}_{\alpha, T}(\mathcal X_t = 0) - 1 \big) \geq \lim_{T\to \infty} \lim_{t \downarrow 0} t^{-1}\big(\mathbf Q^+_{\alpha, T}(\mathcal X_t = 0) - 1 \big) = -\alpha \|v/\sqrt{\omega}\|^2
	\end{equation*}
	where the last equality follows either by diagonalizing $H_\alpha^+$ and applying Propositions \ref{Proposition: GSE in terms of renewal transform} and \ref{Proposition: Renewal transform Van Hove} (as well as $\langle \Omega, H_\alpha^+ \Omega \rangle = 0$), or by using that we have by \eqref{Equation: Characterization of q for VH}
	\begin{equation*}
		\partial_t \mathbf Q^+_{\alpha, T}(\mathcal X_t = 0)|_{t = 0} = \partial_t \exp\Big(-\alpha \int_0^t \mathrm ds \int_t^T \mathrm dr \, g^+(r-s) \Big) \Big|_{t = 0} = -\alpha \int_0^T g^+(\tau) \, \mathrm d\tau
	\end{equation*}
	for every $T>0$ such that
	\begin{equation*}
		 \lim_{T \to \infty}\partial_t \mathbf Q^+_{\alpha, T}(\mathcal X_t = 0)|_{t = 0} = -\alpha \|v/\sqrt{\omega} \|^2.
	\end{equation*}
	Hence,
	\begin{equation}
		\label{Equation: Lower bound rate of growth GSE}
		\liminf_{\alpha \to \infty} \frac{E_\alpha}{\alpha} \geq -\|v/\sqrt{\omega} \|^2.
	\end{equation}
	On the other hand, by Proposition \ref{Proposition: Lower bound for Renewal transform} there exists for every $\varepsilon\in (0, 1)$ and $T>0$ an $\alpha_0>0$ such that $\widehat{\mathbf Q}_{\alpha, T} \succeq_{\operatorname{RT}} \mathbf Q_{(1-\varepsilon)\alpha, T}^+$ for all $\alpha \geq \alpha_0$. This yields with Proposition \ref{Proposition: GSE in terms of point process}
	\begin{equation*}
		E_\alpha \leq \lim_{t \downarrow 0} t^{-1}\big(\widehat{\mathbf Q}_{\alpha, T}(\mathcal X_t = 0) - 1 \big) \leq \lim_{t \downarrow 0} t^{-1}\big(\mathbf Q^+_{(1-\varepsilon)\alpha, T}(\mathcal X_t = 0) - 1 \big) = -(1-\varepsilon)\alpha \int_0^T g^+(\tau) \, \mathrm d\tau
	\end{equation*}	
	for all $\alpha \geq \alpha_0$ such that
	\begin{equation}
		\label{Equation: Upper bound rate of growth GSE}
		\limsup_{\alpha \to \infty} \frac{E_\alpha}{\alpha} \leq -(1-\varepsilon) \int_0^T g^+(\tau) \, \mathrm d\tau.
	\end{equation}
	Taking the limits $\varepsilon\downarrow0$ and $T\to \infty$ in \eqref{Equation: Upper bound rate of growth GSE} yields the claim with \eqref{Equation: Lower bound rate of growth GSE}.
\end{proof}

\begin{proof}[Proof of Theorem \ref{Theorem: strong-coupling asymptotics of vacuum overlap}]
	It follows directly from \eqref{Equation: atom of spectral measure in gse} that
	\begin{equation*}
		\liminf_{\alpha \to \infty} \frac{\log( |\langle \Omega, \phi_\alpha \rangle|^2)}{\alpha} \geq -\|v/\omega\|^2.
	\end{equation*}
	Now, let $T>0$ and $\varepsilon\in (0, 1)$. By Proposition \ref{Proposition: Lower bound for Renewal transform}, there exists some $\alpha_0>0$ such that $\widehat{\mathbf Q}_{\alpha, T} \succeq_{\operatorname{RT}} \mathbf Q_{(1-\varepsilon)\alpha, T}^+$ for all $\alpha \geq \alpha_0$. Then Proposition \ref{Proposition: GSE in terms of point process} and \eqref{Equation: integral over w} imply that
	\begin{equation*}
		|\langle \Omega, \phi_\alpha \rangle|^2 \leq \widehat{\mathbf Q}_{\alpha, T}(\mathcal X_{T/2} = 0) \leq \mathbf Q_{(1-\varepsilon)\alpha, T}^+(\mathcal X_{T/2} = 0) \leq \exp\Big(-(1-\varepsilon) \alpha\int_0^{T/2} \mathrm d\tau \, \tau g^+(\tau) \Big)
	\end{equation*}
	and hence
	\begin{equation}
		\label{Equation: Upper estimate on limsup vacuum overlap}
		\limsup_{\alpha \to \infty} \frac{\log( |\langle \Omega, \phi_\alpha \rangle|^2)}{\alpha} \leq -(1-\varepsilon) \int_0^{T/2} \mathrm d\tau \, \tau g^+(\tau).
	\end{equation}
	Taking the limits $T \to \infty, \, \varepsilon \downarrow 0$ in \eqref{Equation: Upper estimate on limsup vacuum overlap} yields 
	\begin{equation*}
		\limsup_{\alpha \to \infty} \frac{\log( |\langle \Omega, \phi_\alpha \rangle|^2)}{\alpha} \leq -\|v/\omega\|^2
	\end{equation*}
	concluding the proof.
\end{proof}

\section{Strong-coupling asymptotics of the expected boson number}
\label{Section: Strong coupling asymptotics of the expected boson number}
In this section, we will prove Theorem \ref{Theorem: strong-coupling asymptotics expected boson number} i.e.\ derive the strong-coupling asymptotics of the expected boson number in the ground state of $H_\alpha(0)$. Throughout the section, we will assume that \eqref{Assumption: Assumption 1} and \eqref{Equation: Assumption regularity} hold and that $\omega$ is massive.
The proof will mainly consist of the following two steps.
\begin{enumerate}
	\item We prove the representation of the expected boson number in terms of $\hatQ$ given in Theorem \ref{Theorem: Ground state energy and expected boson number in terms of point process}.
	\item We prove the bound $\mathbf Q^+_{(1-\varepsilon)\alpha, T} \preceq_{\operatorname{MG}}  \widehat{\mathbf Q}_{\alpha, T}$ given in Theorem \ref{Theorem: Main theorem stochastic comparison}.
\end{enumerate}

\begin{prop} 
	\label{Proposition: Expected boson number in terms of point process}
	We have
	\begin{equation}
		\label{Equation: Expected boson number in terms of point process}
		\langle \phi_{\alpha}, \mathbf N \phi_\alpha \rangle = \lim_{T\to \infty}  \frac{1}{T} \int_0^T \widehat{\mathbf E}_{\alpha, T}[N_s] \mathrm ds = \sup_{T>0}  \frac{1}{T} \int_0^T \widehat{\mathbf E}_{\alpha, T}[N_s] \mathrm ds.
	\end{equation}
\end{prop}

\begin{proof}
	We start by noticing that we have by \eqref{Equation: point process as a mixture of PPP} for all measurable $f:\mathcal I \to \R$
	\begin{equation*}
		\int \hatQ(\mathrm d \xi) \, e^{-\int f \mathrm d\xi} = \widehat{\mathbb E}_{\alpha, T}\bigg[ \exp\Big(\int_{\mathcal I} \mu_{\alpha, T}^+(\mathrm ds \mathrm dt \mathrm du) \, e^{-u^2|X_{s, t}|^2/2} (e^{-f(s, t, u)} - 1)  \Big)  \bigg].
	\end{equation*}
	If $f$ does not depend on $u$, i.e. is of the form $f(s, t, u) = \tilde f(s, t)$ for some $\tilde f: \R^2 \to \R$, we hence obtain
	\begin{equation}
		\label{Equation: LT of marginal of Qhat}
		\int \hatQ(\mathrm d \xi) \, e^{-\int f \mathrm d\xi} = \widehat{\mathbb E}_{\alpha, T}\bigg[ \exp\Big( \alpha \iint_{0<s<t<T} \mathrm ds \mathrm dt \, w(t-s, X_{s, t}) (e^{-\tilde f(s, t)} - 1) \Big)  \bigg].
	\end{equation}
	Let $\omega_0 \coloneqq \inf_k \omega(k)$. We define for $\lambda > -\omega_0$
	the Hamiltonian
	\begin{equation*}
		H_{\alpha,\lambda}(0) \coloneqq H_\alpha(0) + \lambda \mathbf N.
	\end{equation*}
	Notice that one obtains $H_{\alpha,\lambda}(0)$ from \eqref{Equation: Hamiltonianof polaron at fixed total momentum} by replacing $\omega$ with $\omega + \lambda$. In particular, we have with \eqref{Equation: FK formula}
	\begin{equation*}
		\langle \Omega, e^{-TH_{\alpha, \lambda}(0)} \Omega \rangle = \mathbb E\Big[\operatorname{exp}\Big( \alpha \iint_{0\leq s < t \leq T} e^{-\lambda|t-s|}w(t-s, X_{s, t}) \, \mathrm ds \mathrm dt \Big) \Big].
	\end{equation*}
	For $f:\R^3 \to \R$ defined by $f(s, t, u) \coloneqq |t-s|$ we hence obtain with \eqref{Equation: LT of marginal of Qhat}
	\begin{align}
		\label{Equation: quotient of partition functions}
		\frac{\langle \Omega, e^{-TH_{\alpha, \lambda}(0)} \Omega \rangle}{\langle \Omega, e^{-TH_{\alpha}(0)} \Omega \rangle} &= \widehat{\mathbb E}_{\alpha, T}\Big[\operatorname{exp}\Big( \alpha \iint_{0\leq s < t \leq T} (e^{-\lambda|t-s|} -1)w(t-s, X_{s, t}) \, \mathrm ds \mathrm dt \Big) \Big] \nonumber \\
		&=\int \widehat{\mathbf Q}_{\alpha, T}(\mathrm d\xi) \, e^{-\lambda \int_0^T N_r(\xi) \, \mathrm dr}
	\end{align}
	where we used that for every $\xi = \sum_{i=1}^{N(\xi)} \delta_{(I_i, u_i)} \in \mathbf N(\mathcal I)$ with $I_1, \hdots, I_{N(\xi)} \subseteq [0, T]$
	\begin{equation*}
		\int f \mathrm d\xi = \sum_{i=1}^{N(\xi)} |I_i| = \int_0^T  \Big(\sum_{i=1}^{N(\xi)} \1_{ \{r \in I_i \} } \Big) \mathrm dr = \int_0^T N_r(\xi) \, \mathrm dr.
	\end{equation*}
	We define the functions
	\begin{equation*}
		F_{\alpha, T}:(-\omega_0, \infty) \to \R, \quad F_{\alpha, T}(\lambda) \coloneqq -\frac{1}{T}\log 	\frac{\langle \Omega, e^{-TH_{\alpha, \lambda}(0)} \Omega \rangle}{\langle \Omega, e^{-TH_{\alpha}(0)} \Omega \rangle}
	\end{equation*}
	such that
	\begin{equation*}
		F_{\alpha}(\lambda) \coloneqq \lim_{T\to \infty} F_{\alpha, T}(\lambda) = \inf \sigma(H_{\alpha, \lambda}(0)) - \inf \sigma(H_{\alpha}(0)).
	\end{equation*}
	As $\omega$ is massive, $\mathbf N$ is relatively form bounded with respect to $H_\alpha(0)$ and $E_\alpha$ is a simple isolated eigenvalue of $H_\alpha(0)$. We hence have \cite[Ch.\ VII §4]{Kato.1980}
	\begin{equation*}
		F'_\alpha(0) = \langle \phi_{\alpha}, \mathbf N \phi_\alpha \rangle
	\end{equation*}
	by the Hellmann--Feynman formula.
	On the other hand, $F_{\alpha, T}$ is concave for every $T>0$ by \eqref{Equation: quotient of partition functions} and the $\operatorname{log}$-convexity of moment generating functions. Hence
	\begin{equation*}
		 \langle \phi_{\alpha}, \mathbf N \phi_\alpha \rangle = F'_\alpha(0) = \lim_{T\to \infty} F_{\alpha, T}'(0) = \lim_{T\to \infty}  \frac{1}{T} \int_0^T \widehat{\mathbf E}_{\alpha, T}[N_s] \mathrm ds.
	\end{equation*}
	To conclude the proof of  \eqref{Equation: Expected boson number in terms of point process}, we notice that we have by Propositions \ref{Propostion: FKG for Qhat} and \ref{Proposition: split Q in two parts by conditioning} for all $T_1, T_2>0$
	\begin{equation*}
		\int_0^{T_1 + T_2} \widehat{\mathbf E}_{\alpha, T_1 + T_2}[N_t] \, \mathrm dt \geq \int_0^{T_1 + T_2} \widehat{\mathbf E}_{\alpha, T_1 + T_2}[N_t|\mathcal X_{T_1} = 0] \, \mathrm dt = \int_0^{T_1} \widehat{\mathbf E}_{\alpha, T_1}[N_t] \, \mathrm dt +  \int_0^{T_2} \widehat{\mathbf E}_{\alpha, T_2}[N_t] \, \mathrm dt
	\end{equation*}
	i.e. $T\mapsto \int_0^T \widehat{\mathbf E}_{\alpha, T}[N_r] \, \mathrm dr$ is superadditive such that we obtain
	\begin{equation*}
		\lim_{T\to \infty} \frac{1}{T}\int_0^T \widehat{\mathbf E}_{\alpha, T}[N_r] \, \mathrm dr = \sup_{T>0} \frac{1}{T}\int_0^T \widehat{\mathbf E}_{\alpha, T}[N_r] \, \mathrm dr
	\end{equation*}	
	by Fekete's lemma.	
\end{proof}

\begin{prop}
	\label{Proposition: lower bound MGF}
	For every $\varepsilon\in (0, 1)$ and $T>0$ there exists some $\alpha_0$ such that for all $\alpha \geq \alpha_0$
	\begin{equation*}
		\hatQ \succeq_{\operatorname{MG}} \mathbf Q_{(1-\varepsilon)\alpha, T}^+.
	\end{equation*}
\end{prop}

\begin{proof}
	Let $\varepsilon\in (0, 1)$ and $T>0$. By Proposition \ref{Proposition: lower bound expected value w} there exists some $\alpha_0>0$ such that 
	\begin{equation*}
		\widehat{\mathbb E}_{\alpha, T}[w(t-s, X_{s, t})] \geq (1- \varepsilon) w(t-s, 0)
	\end{equation*}
	for all $\alpha \geq \alpha_0$ and $s, t \in [0, T]$ with $s\leq t$.
	Assume $f:\mathcal I \to [0, \infty)$ is measurable and does not depend on $u$, i.e. is of the form $f(s, t, u) = \tilde f(s, t)$ for some $\tilde f: \R^2 \to [0, \infty)$. We then obtain with \eqref{Equation: LT of marginal of Qhat} and Jensen's inequality
	\begin{align*}
		\int \hatQ(\mathrm d \xi) \, e^{\int f \mathrm d\xi}
		&\geq \exp\Big( \alpha \iint_{0<s<t<T} \mathrm ds \mathrm dt \, \widehat{\mathbb E}_{\alpha, T}[w(t-s, X_{s, t})]  (e^{\tilde f(s, t)} - 1)  \Big)  \\
		&\geq \exp\Big( \alpha \iint_{0<s<t<T}\mathrm ds \mathrm dt\, (1-\varepsilon) w(t-s, 0)  (e^{\tilde f(s, t)} - 1)   \Big) \\
		&= \exp\Big( \int_{\mathcal I} \mu^+_{(1-\varepsilon)\alpha, T}(\mathrm ds \mathrm dt \mathrm du) (e^{f(s, t, u)} - 1) \Big) \\
		&= \int \mathbf Q^+_{(1-\varepsilon)\alpha, T}(\mathrm d \xi) \, e^{\int f \mathrm d\xi}
	\end{align*}
	where the second to last equality follows from \eqref{Equation: Definition of g+-}.
\end{proof}

\begin{proof}[Proof of Theorem \ref{Theorem: strong-coupling asymptotics expected boson number}]
	Under $\mathbf Q_{\alpha, T}^+$ we have for every $r\in [0, T]$
	\begin{equation*}
		N_r \sim \operatorname{Poi} \Big(\alpha \int_{0}^r \mathrm ds \int_r^T \mathrm dt \, g^+(t-s)   \Big)
	\end{equation*}
	such that
	\begin{align}
		\label{Equation: Average over expected boson number for Qplus}
		\int_0^T \mathrm dr \, \mathbf E_{\alpha, T}^+[N_r] &= \alpha \int_0^T \mathrm dr \int_{0}^r \mathrm ds \int_r^T \mathrm dt \, g^+(t-s) \nonumber\\ 
		&= \alpha  \int_{0}^T \mathrm ds \int_s^T \mathrm dt |t-s|g^+(t-s)
		= \alpha \int_0^T \mathrm du \int_0^u \mathrm d \tau \, \tau g^+(\tau)
	\end{align}	
	for all $T>0$. By Cesàro’s theorem, this leads to
	\begin{equation*}
		\lim_{T\to \infty} \frac{1}{T} \int_0^T \mathrm dr \, \mathbf E_{\alpha, T}^+[N_r]  = \alpha \int_0^\infty \mathrm d \tau\, \tau g^+(\tau) = \alpha \|v/\omega \|^2.
	\end{equation*}
	With Propositions \ref{Proposition: Expected boson number in terms of point process} and \ref{Propostion: First bounds on Qhat}, we hence obtain
	\begin{equation*}
		\langle \phi_\alpha, \mathbf N \phi_\alpha \rangle = \lim_{T\to \infty} \frac{1}{T} \int_0^T \widehat{\mathbf E}_{\alpha, T}[N_r] \, \mathrm dr \leq \lim_{T\to \infty} \frac{1}{T} \int_0^T \mathbf E^+_{\alpha, T}[N_r] \, \mathrm dr= \alpha \|v/\omega \|^2
	\end{equation*}
	for all $\alpha>0$ such that
	\begin{equation*}
		\limsup_{\alpha \to \infty} \frac{\langle \phi_\alpha, \mathbf N \phi_\alpha \rangle}{\alpha} \leq \|v/\omega \|^2.
	\end{equation*}
	Now, let $T>0$ and $\varepsilon\in (0, 1)$. By Theorem \ref{Theorem: Main theorem stochastic comparison}, there exists some $\alpha_0>0$ such that $\hatQ \succeq_{\operatorname{MG}} \mathbf Q_{(1-\varepsilon)\alpha, T}^+$ for all $\alpha \geq \alpha_0$. For $r\in [0, T]$ set $f_r \coloneqq \1_{(-\infty, r] \times (r, \infty) \times (0, \infty)} $ such that $N_r(\xi) = \int f_r \mathrm d\xi$ for all $\xi \in \mathbf N_{\operatorname{f}}(\mathcal I)$. We then have 
	\begin{align*}
		\hatEQ[N_r] &= \lim_{t\downarrow 0} t^{-1} \int \big( e^{ t\int f_r \mathrm d\xi} -1 \big) \, \hatQ(\mathrm d\xi) \\
		&\geq \lim_{t\downarrow 0} t^{-1} \int \big( e^{ t \int f_r \mathrm d\xi} -1 \big) \, \mathbf Q^+_{(1-\varepsilon)\alpha, T}(\mathrm d\xi) = \mathbf E^+_{(1-\varepsilon)\alpha, T}[N_r].
	\end{align*}
	By Theorem \ref{Theorem: Ground state energy and expected boson number in terms of point process} and \eqref{Equation: Average over expected boson number for Qplus}, we hence have
	\begin{equation*}
		\langle \phi_\alpha, \mathbf N \phi_\alpha \rangle \geq \frac{1}{T} \int_0^T \widehat{\mathbf E}_{\alpha, T}[N_r] \, \mathrm dr \geq \frac{1}{T} \int_0^T \mathbf E_{(1-\varepsilon)\alpha, T}^+[N_r] \, \mathrm dr = \frac{(1 - \varepsilon)\alpha}{T} \int_0^T \mathrm du \int_0^u \mathrm d \tau \, \tau g^+(\tau)
	\end{equation*}
	such that
	\begin{equation}
		\label{Equation: Lower bound growth expected boson number}
		\liminf_{\alpha \to \infty} \frac{\langle \phi_\alpha, \mathbf N \phi_\alpha \rangle}{\alpha} \geq \frac{(1 - \varepsilon)}{T} \int_0^T \mathrm du \int_0^u \mathrm d \tau \, \tau  g^+(\tau).
	\end{equation}
	Taking the limits $\varepsilon \downarrow 0$ and $T\to \infty$ in \eqref{Equation: Lower bound growth expected boson number} hence yields
	\begin{equation*}
		\liminf_{\alpha \to \infty} \frac{\langle \phi_\alpha, \mathbf N \phi_\alpha \rangle}{\alpha} \geq \int_0^\infty \mathrm d \tau \, \tau  g^+(\tau) = \|v/\omega \|^2
	\end{equation*}
	and thereby finishes the proof.
\end{proof}

\section{Bounds on the effective mass}
\label{Section: Bounds on the effective mass}
In the following, we will show the upper and lower bounds on the effective mass given in Theorem \ref{Theorem: strong-coupling asymptotics of effective mass}. Throughout the section, we will assume that \eqref{Assumption: Assumption 1} and \eqref{Equation: Assumption regularity} hold and that $\omega$ is massive. 
Considering the representation \eqref{Equation: Effective mass in terms of point process}, in order to derive an upper bound on the effective mass, we will need to derive a lower bound on $\sigma_T^2$. In order to do so, we will apply the representation \cite{MukherjeeVaradhan.2020}
\begin{equation}
	\label{Equation: Variational problem MV}
	\frac{1}{T}\sigma_T^2(\xi) = \sup_{h\in H_T} 2\frac{h(T)-h(0)}{\sqrt{T}} - \int_0^T (h'(t))^2 \, \mathrm dt - \sum_{i=1}^{N(\xi)} u_i^2 |h(t_i) - h(s_i)|^2
\end{equation}
for $\xi = \sum_{i=1}^{N(\xi)} \delta_{(s_i, t_i, u_i)} \in \mathbf N_f(\mathcal I)$ with $[s_i, t_i) \subseteq [0, T]$ for all $i=1, \hdots, N(\xi)$, where $H_T$ denotes the set of absolutely continuous functions on $[0, T]$ with square-integrable derivative. 
Substituting $f = \sqrt{T} h'$ in \eqref{Equation: Variational problem MV} allows us to rewrite
\begin{equation}
	\label{Equation: sigma in terms of maximizer}
	\sigma_T^2(\xi) = \sup_{f\in L^2[0, T]} \Psi(\xi, f)
\end{equation}
where
\begin{equation*}
	 \Psi(\xi, f) \coloneqq 2\int_0^T f(t) \, \mathrm dt - \int_0^T f(t)^2 \, \mathrm dt - \sum_{i=1}^{N(\xi)} u_i^2 \Big(\int_{s_i}^{t_i} f(t) \, \mathrm dt \Big)^2.
\end{equation*}
Let $r_1 \leq \hdots \leq r_{2N(\xi)}$ be such that
\begin{equation*}
	\{r_1, \hdots r_{2N(\xi)} \} = \big\{ s_1, t_1, \hdots, s_{N(\xi)}, t_{N(\xi)} \big\}
\end{equation*}
and set $r_0 \coloneqq 0$, $r_{2N(\xi)+1} \coloneqq T$. Using Jensen's inequality, one can easily show that
\begin{equation*}
	 \Psi(\xi, f) \leq \Psi(\xi, \overline f) \quad \text{ where } \overline f(t) \coloneqq \frac{1}{r_{i+1} - r_i} \int_{r_i}^{r_{i+1}} f(t) \, \mathrm dt \quad \text{ where $i$ is s.t. }t\in [r_i, r_{i+1})
\end{equation*}
for every $t\in [0, T)$ and where $\overline f(T)$ is chosen arbitrarily.
Hence, the supremum in \eqref{Equation: sigma in terms of maximizer} can be restricted to all functions that are piecewise constant on the intervals $[r_i, r_{i+1})$, $i=0, \hdots, 2N(\xi)$.

Recall that we defined $\mathcal J$ in \eqref{Equation: definition set of unlabelled intervals} as the set of (unmarked) intervals, where we identify $(s, t) \in \mathcal J$ with the interval $[s, t)$. 
If $\xi = \sum_{i=1}^{N(\xi)} \delta_{(I_i, u_i)}$ with $I_1, \hdots I_{N(\xi)} \in \mathcal J$ and $u_1, \hdots u_{N(\xi)} > 0$ is such that $I_i \subseteq [0, T]$ for all $i$ and $I_i \cap I_j = \emptyset$ for all $i\neq j$, one may calculate directly from \eqref{Equation: definition of sigma}
\begin{equation*}
	\sigma_T^2(\xi) = D_T(\xi) + \sum_{i=1}^{N(\xi)} \frac{|I_i|}{1 + u_i^2 |I_i|} \quad \text{ where } D_T(\xi) \coloneqq \int_0^T \1_{\{ \mathcal X_t(\xi) = 0\}} \mathrm dt
\end{equation*}
and where $|I_i|$ denotes the length of the interval $I_i$, see \cite[Lemma 3.3]{BetzPolzer.2023}. Hence, the maximizer of $\Psi$ is in this case
\begin{equation}
	\label{Equation: Maximizer of Phi for disjoint intervals}
	f(t) = \begin{cases}
		\frac{1}{1 + u_i^2 |I_i|} \quad &\text{ if $i$ is s.t.\ } t \in I_i \\
		1 \quad &\text{ if } t \notin \bigcup_{i} I_i.
	\end{cases}
\end{equation}
As it turns out, the natural generalization of \eqref{Equation: Maximizer of Phi for disjoint intervals} to the case of overlapping intervals
\begin{equation}
	\label{Equation: tester for lower bound on sigma}
	f(t) = \frac{1}{1 + \sum_{i=1}^{N(\xi)} \1_{\{t \in I_i\} }u_i^2 |I_i|}
\end{equation}
is sufficient to obtain the (presumably sharp) upper bound on the rate of growth of the effective mass given in Theorem \ref{Theorem: strong-coupling asymptotics of effective mass}.

\begin{prop}
	\label{Proposition: Lower bound on sigma}
	For every $\xi = \sum_{i=1}^{N(\xi)} \delta_{(I_i, u_i)} \in \mathbf N_{\operatorname{f}}(\mathcal I)$ with $ I_i \subseteq [0,T]$ for all $i=1, \hdots, N(\xi)$ we have
	\begin{equation*}
		\tfrac{1}{T}\sigma^2_T(\xi)\geq \frac{1}{1 + \frac{1}{T}\sum_{i=1}^{N(\xi)} u_i^2 |I_i|^2}.
	\end{equation*}
\end{prop}

\begin{proof}
	Let $f$ be defined by \eqref{Equation: tester for lower bound on sigma}.
	We then have by Jensen's inequality
	\begin{align*}
		\Psi(\xi, f) &\geq 2 \int_0^T f(t) \, \mathrm dt - \int_0^T f(t)^2 \, \mathrm dt - \sum_{i=1}^{N(\xi)} u_i^2 |I_i| \int_{I_i} f(t)^2 \, \mathrm dt \\
		&=\int_0^T \Big(2f(t) - f(t)^2 - \sum_{i} u_i^2 |I_i| \1_{\{t \in I_i\}} f(t)^2 \Big) \mathrm dt = \int_0^T \frac{1}{1 + \sum_{i} \1_{\{t \in I_i\} }u_i^2 |I_i|} \, \mathrm dt.
	\end{align*}
	Another application of Jensen's inequality yields
	\begin{equation*}
			\tfrac{1}{T}\sigma_T^2(\xi) \geq \tfrac{1}{T} \Psi(\xi, f) \geq \frac{1}{1 + \frac{1}{T} \int_0^T \sum_i \1_{\{t \in I_i\} }u_i^2 |I_i| \, \mathrm dt} = \frac{1}{1 + \frac{1}{T}\sum_{i=1}^{N(\xi)} u_i^2 |I_i|^2}. \qedhere
	\end{equation*}
\end{proof}

\begin{prop}
	\label{Proposition: Upper bound on effective mass}
	We have for all $\alpha >0$
	\begin{equation*}
		m_{\operatorname{eff}}(\alpha) \leq 1 + \alpha M_{\operatorname{Pek}}.
	\end{equation*}
\end{prop}

\begin{proof}
	As in the proof of Proposition \ref{Proposition: renewal transform polaron}, we denote by $\mathbf Q_{\alpha}^+$ the law of a Poisson point process with intensity measure
	\begin{equation*}
		\mu_{\alpha}^+(\mathrm ds \mathrm dt \mathrm du) \coloneqq \alpha \1_{\{0<s<t\}} \, \mathrm ds \mathrm dt\kappa^+(t-s, \mathrm du)
	\end{equation*}
	such that $\mathbf Q_{\alpha, T}^+$ can be obtained by restricting $\mathbf Q_{\alpha}^+$ to $[0, T]^2 \times (0, \infty)$. We rewrite the intensity measure as
	\begin{equation*}
		\mu_{\alpha}^+(\mathrm ds \mathrm dt \mathrm du) = \beta(\alpha) \hat g^+(t-s) \1_{\{0< s < t\}}\,  \mathrm ds \mathrm dt\hat \kappa^+(t-s, \mathrm du)
	\end{equation*}
	where
	\begin{equation*}
		\beta(\alpha) \coloneqq \alpha \|v/\sqrt{\omega} \|^2, \quad \hat g^+(t) \coloneqq \frac{1}{\|v/\sqrt{\omega} \|^2} g^+(t), \quad \hat{\kappa}^+(t, \mathrm du) \coloneqq \frac{1}{g^+(t)} \kappa^+(t, \mathrm du).
	\end{equation*}
	This allows us to identify $\mathbf Q_{\alpha}^+$ as the law of a marked $M/G/\infty$ queue $\eta = \sum_{n=1}^\infty \delta_{(s_n, t_n, u_n)}$ where the arrival process $\sum_{n=1}^\infty \delta_{s_n}$ is a homogeneous Poisson point process on $[0, \infty)$ with intensity $\beta(\alpha)$, where the sequence $(\tau_n, u_n)_n \coloneqq (t_n - s_n, u_n)_n$ is iid, independent of the arrival process and where the distribution of $(\tau_1, u_1)$ is given by $\hat g^+(t)\,\hat\kappa^+(t, \mathrm du)  \mathrm dt$. In other words, the service times $\tau_n$ have density $\hat g^+$ and the mark $u_n$ has conditionally on $\tau_n$ distribution $\hat\kappa^+(\tau_n, \, \cdot \, )$.
	We then obtain $\mathbf Q_{\alpha, T}^+$ as the law of the process $\eta_T$ of all customers in $\eta$ that arrive before $T$ conditionally on the event that no customer is present at time $T$. Considering the representation of the effective mass given in \eqref{Equation: Effective mass in terms of point process}, we obtain with Propositions \ref{Propostion: First bounds on Qhat} and \ref{Proposition: Lower bound on sigma}
	\begin{equation}
			\label{Equation: Upper bound on effective mass in terms of queue}
			m_{\operatorname{eff}}(\alpha) \leq \bigg(\lim_{T\to\infty}\mathbb E\bigg[\frac{1}{1 + \frac{1}{T}\sum_{i=1}^{N(\eta_{T})} u_i^2 \tau_i^2} \Big|\mathcal X_T(\eta) = 0 \bigg]\bigg)^{-1}.
	\end{equation}
	By the elementary renewal theorem (see e.g.\ \cite[Ch.\ IV, Proposition 1.4]{Asmussen.2003}) and the law of large numbers, we have
	\begin{equation*}
		\frac{1}{T}\sum_{i=1}^{N(\eta_{T})} u_i^2 \tau_i^2  = \frac{N(\eta_T)}{T} \frac{1}{N(\eta_T)} \sum_{i=1}^{N(\eta_T)}u_i^2 \tau_i^2 \to \beta(\alpha) \mathbb E\big[u_1^2 \tau_1^2\big]
	\end{equation*}
	almost surely as $T\to \infty$. Let $T_1 = \inf\{t>s_1: N_t(\eta)= 0\}$ denote the length of the first busy cycle, i.e.\ the first time until the queue returns to being empty. As
	\begin{equation*}
		\mathbb E[\tau_1] = \int_0^\infty t \hat g^+(t) \, \mathrm dt = \|v/\omega\|^2/ \|v/\sqrt{\omega}\|^2 <  \infty
	\end{equation*}
	$T_1$ has finite expected value $\mathbb E[T_1] = e^{\beta(\alpha)\mathbb E[\tau_1]}/\beta(\alpha)$
	such that a standard application of the key renewal theorem (see e.g.\ \cite[Ch.\ IV, Theorem 4.3]{Asmussen.2003} for the latter) yields
	\begin{equation*}
		\lim_{T \to \infty} \mathbb P(\mathcal X_T(\eta) = 0) = \frac{1}{\beta(\alpha) \mathbb E[T_1]} = e^{-\alpha \|v/\omega\|^2} > 0.
	\end{equation*}
	The dominated convergence theorem yields
	\begin{align*}
		&\bigg|\mathbb E\Big[\frac{1}{1 + \frac{1}{T}\sum_{i=1}^{N(\eta_T)} u_i^2 \tau_i^2} \Big| \mathcal X_T(\eta) = 0  \Big] - \frac{1}{1+ \beta(\alpha)\mathbb E[u_1^2 \tau_1^2] } \bigg| \\
		&\leq \frac{1}{\mathbb P(\mathcal X_T(\eta) = 0)}\mathbb E\Big[ \Big|\frac{1}{1 + \frac{1}{T}\sum_{i=1}^{N(\eta_T)} u_i^2 \tau_i^2} - \frac{1}{1+ \beta(\alpha)\mathbb E[u_1^2 \tau_1^2] } \Big| \cdot \1_{\{\mathcal X_T(\eta) = 0\}}  \Big] \to 0
	\end{align*}
	as $T\to \infty$ such that we obtain with \eqref{Equation: Upper bound on effective mass in terms of queue}
	\begin{equation*}
		m_{\operatorname{eff}}(\alpha) \leq 1 + \beta(\alpha) \mathbb E[u_1^2 \tau_1^2].
	\end{equation*}
	Now
	\begin{equation*}
		 \beta(\alpha) \mathbb E[u_1^2 \tau_1^2] = \beta(\alpha) \int_{(0, \infty)} \mathrm dt \, \hat g^+(t) t^2 \int_{(0, \infty)} \hat \kappa^+(t, \mathrm du) \, u^2 = \alpha  \int_{(0, \infty)} \mathrm dt \, t^2 \int_{(0, \infty)} \kappa^+(t, \mathrm du) \, u^2
	\end{equation*}
	such that we obtain with \eqref{Equation: second moment of kappa}
	\begin{equation*}
		\beta(\alpha) \mathbb E[u_1^2 \tau_1^2]  = \frac{\alpha}{d} \int_{\R^d} \mathrm dk |k|^2 |v(k)|^2 \int_0^\infty \mathrm dt \, t^2 e^{-\omega(k)t} =  \frac{2\alpha}{d} \int_{\R^d} \mathrm dk |k|^2 \frac{|v(k)|^2}{\omega(k)^3}  =  \alpha M_{\operatorname{Pek}} 
	\end{equation*}
	and the claim follows.
\end{proof}
We will now finish the proof of Theorem \ref{Theorem: strong-coupling asymptotics of effective mass} by showing that $m_{\operatorname{eff}}$ diverges linearly with $\alpha$.
Considering the proof of the upper bound on $m_{\operatorname{eff}}$ given in Proposition \ref{Proposition: Upper bound on effective mass}, we will proceed by first deriving a suitable upper bound on $\sigma_T^2$ and then applying the lower bound $\hatQ \succeq \Qminus$. Rather than using the representation of $\sigma_T^2$ in terms of the maximization problem \eqref{Equation: sigma in terms of maximizer}, we will use the representation of $\sigma_T^2$ in terms of a minimization problem:
 Let $(B_t)_{t \geq 0}$ be a one-dimensional Brownian motion and let $(Z_i)_{i\in \N}$ be a sequence of iid $\mathcal N(0, 1)$ distributed random variables that is independent of $B$, all defined on some probability space $(\Sigma, \mathcal F, \mathbb P)$. For an (unmarked) interval $I = (s, t) \in \mathcal J$ with $s\geq 0$, we set $B_I \coloneqq B_{s, t} \coloneqq B_t - B_s$.
For $\xi = \sum_{i=1}^{N(\xi)} \delta_{(I_i, u_i)} \in \mathbf N_{\operatorname{f}}(\mathcal I)$ with $I_1, \hdots, I_{N(\xi)} \subset [0, T]$ we then have \cite[Proposition 3.2]{BetzPolzer.2023}
\begin{equation*}
	\sigma_T^2(\xi) = \operatorname{dist}_{L^2(\Sigma)} \big( B_{0, T}, \mathcal V_\xi \big)^2 \quad \text{ where } \quad  \mathcal V_\xi \coloneqq \operatorname{span}\big\{u_i B_{I_i} + Z_i:\, 1\leq i\leq N(\xi)\big\} \subset L^2(\Sigma, \mathcal F, \mathbb P)
\end{equation*}
We define for $t\geq 0$
\begin{equation*}
	U_t(\xi) \coloneqq \sum_{i=1}^{N(\xi)} u_i \1_{\{t \in I_i\}}.
\end{equation*}
\begin{prop}
	\label{Proposition: Upper bound on sigma}
	For every $\xi = \sum_{i=1}^{N(\xi)} \delta_{(I_i, u_i)} \in \mathbf N_{\operatorname{f}}(\mathcal I)$ with $I_i \subseteq [0,T]$ for all $i=1, \hdots, N(\xi)$ we have
	\begin{equation*}
		\tfrac{1}{T} \sigma_T^2(\xi) \leq V_T(\xi) \quad \text{ where } \quad V_T(\xi) \coloneqq
			\frac{\tfrac{1}{T} \int_0^T U_t(\xi)^2 \, \mathrm dt - \Big(\tfrac{1}{T} \int_0^T U_t(\xi) \, \mathrm dt \Big)^2 + \tfrac{1}{T}N(\xi)}{ \tfrac{1}{T} \int_0^T U_t(\xi)^2 \, \mathrm dt + \tfrac{1}{T}N(\xi)}
	\end{equation*}
	if $\xi \neq 0$ and $V_T(0) \coloneqq 1$.
\end{prop}

\begin{proof}
	We assume w.l.o.g.\ that $\xi \neq 0$.
	We abbreviate $\langle \, \cdot \, , \, \cdot \, \rangle \coloneqq \langle \, \cdot \, , \, \cdot \, \rangle_{L^2(\Sigma)}$ and $\| \, \cdot \, \| \coloneqq \| \, \cdot \, \|_{L^2(\Sigma)}$.
	We decompose $B_{0, T} = B^{\parallel}_{0, T} + B^{\perp}_{0, T}$ where $B^{\parallel}_{0, T} \in \mathcal V_\xi$ and $B^{\perp}_{0, T} \in \mathcal V_\xi^\perp$. 
	As $\|B_{0, T}\|^2 = T$, we have
	\begin{equation*}
		\sigma_T^2(\xi) = \|B^{\perp}_{0, T}\|^2 = T - \|B^{\parallel}_{0, T}\|^2 = T - \sup_{V\in \mathcal V_\xi \setminus \{0\} } \Big\langle \frac{V}{\|V\|}, B_{0, T} \Big \rangle^2
	\end{equation*}
	such that
	\begin{equation}
		\label{Equation: Estimate on sigma in using testvector}
		\frac{1}{T} \sigma_T^2(\xi) \leq 1 - \frac{1}{T}\Big\langle \frac{V}{\|V\|}, B_{0, T} \Big \rangle^2 \quad \text{ where }V \coloneqq \sum_{i=1}^{N(\xi)}(u_i B_{I_i} + Z_i).
	\end{equation}
	
	Notice that $B_{I_i}$ and $Z_j$ are for all $i, j =1, \hdots, N(\xi)$ orthogonal in $L^2(\Sigma)$ as they are independent and have mean zero. Hence
	\begin{align*}
		\|V\|^2 = \sum_{i, j=1}^{N(\xi)}(u_i u_j |I_i \cap I_j | + \delta_{ij})
		=\int_0^T \Big(\sum_{i, j=1}^{N(\xi)} u_i u_j \1_{\{ t\in I_i\}} \1_{\{t \in I_j\}} \Big) \mathrm dt + N(\xi)
		= \int_0^T U_t(\xi)^2 \, \mathrm dt + N(\xi)
	\end{align*}
	as well as
	\begin{equation*}
		\langle V, B_{0, T} \rangle_{L^2} = \sum_{i=1}^{N(\xi)} u_i |I_i| =  \int_0^T U_t(\xi) \, \mathrm dt
	\end{equation*}
	such that we obtain with \eqref{Equation: Estimate on sigma in using testvector}
	\begin{equation*}
		\frac{1}{T}\sigma_T^2(\xi) \leq 1 - \frac{1}{T}\frac{\Big(\int_0^T U_t(\xi) \, \mathrm dt\Big)^2}{\int_0^T U_t(\xi)^2 \, \mathrm dt + N(\xi)} = \frac{\tfrac{1}{T} \int_0^T U_t(\xi)^2 \, \mathrm dt - \Big(\tfrac{1}{T} \int_0^T U_t(\xi) \, \mathrm dt \Big)^2 + \tfrac{1}{T}N(\xi)}{ \tfrac{1}{T} \int_0^T U_t(\xi)^2 \, \mathrm dt + \tfrac{1}{T}N(\xi)}. \qedhere
	\end{equation*}
\end{proof}

Notice that if all marked intervals contained in $\xi \in \mathbf N(\mathcal I)$ have mark $c>0$ then $U_t(\xi) = c N_t(\xi)$ for all $t\geq 0$.
In order to apply Proposition \ref{Proposition: Upper bound on sigma} to obtain an upper bound on $\lim_{T\to \infty} T^{-1} \widehat{\mathbf E}_{\alpha, T}[\sigma^2_T]$ and hence a lower bound on the effective mass, it will hence be convenient to bound the expected value of $\sigma_T^2$ with respect to $\widehat{\mathbf Q}_{\alpha, T}$ in terms of its expected value under a point process with constant marks. 
On that note, we denote for $\varepsilon>0$
by $\mathbf Q_{\alpha, \varepsilon, T}$ the law of a Poisson point process with intensity measure
\begin{equation*}
	\varepsilon \alpha \1_{\{0< s < t < T\} } \1_{\{ |t-s| \leq \varepsilon \}} \mathrm ds \mathrm dt\delta_\varepsilon(\mathrm du).
\end{equation*}
and denote by $\mathbf E_{\alpha, \varepsilon, T}$ the expected value taken with respect to $\mathbf Q_{\alpha, \varepsilon, T}$.

\begin{lemma}
	\label{Lemma: Replace Qminus by process with constant marks}
	There exists some $\varepsilon>0$ such that for all $\alpha>0$ and $T>0$
	\begin{equation*}
		\widehat{\mathbf E}_{\alpha, T}[\sigma^2_T]  \leq \mathbf E_{\alpha, \varepsilon, T}[\sigma^2_T] 
	\end{equation*}
\end{lemma}

\begin{proof}
	As a finite measure, $\kappa^+(0, \, \cdot \, )$ has at most countably many atoms. There hence exists some $\tilde \varepsilon>0$ and $c>0$ such that $\kappa^+(0, \{\tilde \varepsilon, c\}) = 0$ and $\kappa^+(0, [\tilde \varepsilon, c])> 0$. Using the dominated convergence theorem in \eqref{Equation: Definition of w and kernel} we have
	\begin{equation*}
		\lim_{t\downarrow 0} \int_{(0, \infty)} e^{-u^2 |x|^2/2}\kappa^+(t, \mathrm du) = \lim_{t\downarrow 0} w(t, x) = w(0, x) = \int_{(0, \infty)} e^{-u^2 |x|^2/2}\kappa^+(0, \mathrm du) 
	\end{equation*}
		for all $x\in \R^d$. Hence, if $\tilde \kappa^+(t, \, \cdot \,)$ denotes for $t\geq 0$ the pushforward of $\kappa^+(t, \, \cdot \, )$ under the map $u \mapsto u^2$ then the Laplace transform of $\tilde \kappa^+(t, \, \cdot \,)$ converges pointwise to the Laplace transform of $\tilde \kappa^+(0, \, \cdot \, )$ as $t\downarrow 0$ and hence $\tilde \kappa^+(t, \, \cdot \,) \to \tilde \kappa^+(0, \, \cdot \,)$ vaguely as $t\downarrow 0$ implying  $\kappa^+(t, \, \cdot \,) \to\kappa^+(0, \, \cdot \,)$ vaguely as $t\downarrow 0$.
		As $\kappa^+(0, \{\tilde \varepsilon, c\}) = 0$, we have by the Portmanteau theorem
	\begin{equation*}
		\lim_{t\downarrow 0}\kappa^+(t, [\tilde \varepsilon, c]) =\kappa^+(0, [\tilde \varepsilon, c]).
	\end{equation*}
	In particular, there exists some $\delta>0$ such that
	\begin{equation}
		\label{Equation: Lower estimate on mass}
		\forall t\in [0, \delta]:\,\kappa^+(t, [\tilde \varepsilon, c]) > \delta.
	\end{equation}
	 Now $\hatQ \succeq {\mathbf Q}_{\alpha, T}^- \succeq {\mathbf Q}_{\alpha, T}^{--}$ where ${\mathbf Q}_{\alpha, T}^{--}$ denotes the law of a Poisson point process with intensity measure
	\begin{equation*}
		\alpha (1 + c^2 \delta)^{-d/2} \1_{\{0<s<t<T\}} \1_{\{|t-s|<\delta\}} \1_{\{\tilde \varepsilon \leq u \leq c\}}\, \mathrm ds \mathrm dt \kappa^+(t-s, \mathrm du).
	\end{equation*}
	Let $\widetilde{\mathbf Q}_{\alpha, T}^{--}$ denote the law of the point process obtained by setting all marks in $\eta \sim \mathbf Q_{\alpha, T}^{--}$ equal to $\tilde \varepsilon$. As $\sigma_T^2$ is decreasing on $\mathbf N_{\operatorname{f}}(\mathcal I)$, and decreasing as a function of the marks $u$ (see \cite[Lemma 3.1]{BetzPolzer.2023} or apply the same argument as in the proof of  Lemma \ref{Lemma: Expected value of qc function decreasing in xi}), we then have 
	\begin{equation}
		\label{Equation: Upper bound on expected sigma}
		\widehat{\mathbf E}_{\alpha, T}[\sigma_T^2] \leq \mathbf E^-_{\alpha, T}[\sigma_T^2] \leq \mathbf E_{\alpha, T}^{--}[\sigma_T^2] \leq \widetilde{\mathbf E}_{\alpha, T}^{--}[\sigma_T^2].
	\end{equation} 
	By the mapping theorem, $\widetilde{\mathbf Q}_{\alpha, T}^{--}$ is the law of a Poisson point process with intensity measure
	\begin{equation*}
			\alpha (1 + c^2 \delta)^{-d/2} \1_{\{0<s<t<T\}} \1_{\{|t-s|<\delta\}} \kappa^+(t-s, [\tilde \varepsilon, c]) \,   \mathrm ds \mathrm dt \delta_{\tilde \varepsilon}(\mathrm du)
	\end{equation*}
	and hence dominates, by \eqref{Equation: Lower estimate on mass}, the law of a Poisson point process with intensity measure
	\begin{equation*}
		\alpha \delta (1 + c^2 \delta)^{-d/2} \1_{\{0<s<t<T\}} \1_{\{|t-s|<\delta\}} \,   \mathrm ds \mathrm dt \delta_{\tilde \varepsilon}(\mathrm du).
	\end{equation*}
	Using once more that $\sigma_T^2$ is decreasing, both on $\mathbf N_{\operatorname{f}}(\mathcal I)$ as well as a function of the marks, yields $\widetilde{\mathbf E}_{\alpha, T}^{--}[\sigma_T^2] \leq \mathbf E_{\alpha, \varepsilon, T}[\sigma_T^2]$ for the choice
	\begin{equation*}
		\varepsilon \coloneqq \min\big( \delta (1 + c^2 \delta)^{-d/2}, \tilde \varepsilon\big) 
	\end{equation*}
	and hence the claim with \eqref{Equation: Upper bound on expected sigma}.
\end{proof}

\begin{prop}
	\label{Proposition: Lower bound on effective mass}
	There exists some $c>0$ such that for all $\alpha >0$
	\begin{equation*}
		m_{\operatorname{eff}}(\alpha) \geq 1 + c \alpha.
	\end{equation*}
\end{prop}

\begin{proof}
	Let $\varepsilon>0$ be as given by Lemma \ref{Lemma: Replace Qminus by process with constant marks}.
	We proceed similarly to the proof of Proposition \ref{Proposition: Upper bound on effective mass}.
	Let $\mathbf Q_{\alpha, \varepsilon}$ denote the law of a Poisson point process with intensity measure
	\begin{equation*}
		\varepsilon\alpha \1_{\{0< s < t \}} \1_{\{t-s \leq \varepsilon \}} \mathrm ds \mathrm dt \delta_\varepsilon(\mathrm du).
	\end{equation*}
	Then we can identify $\mathbf Q_{\alpha, \varepsilon}$ as the law of a marked $M/G/\infty$ queue $\eta = \sum_{n=1}^\infty \delta_{(s_n, t_n, \varepsilon)}$ where the arrival intensity $\beta(\alpha)$ and service time density $\rho$ are given by
	\begin{equation*}
		\beta(\alpha) = \varepsilon^2 \alpha, \quad \rho = \varepsilon^{-1} \1_{[0, \varepsilon]}
	\end{equation*}
	and where all customers are equipped with the mark $\varepsilon$. We then obtain $\mathbf Q_{\alpha, \varepsilon, T	}$ as the law of the process $\eta_T$ of all customers in $\eta$  that arrive before $T$ conditionally on the event that no customer is present at time $T$. Considering the representation of the effective mass in \eqref{Equation: Effective mass in terms of point process}, Proposition \ref{Proposition: Upper bound on sigma} and Lemma \ref{Lemma: Replace Qminus by process with constant marks}, it is sufficient to show that there exists some $c>0$ such that for all $\alpha>0$
	\begin{equation}
		\label{Equation: upper bound that we need to show}
		\lim_{T \to \infty}\mathbb E[V_T(\eta_T)|\mathcal X_T(\eta) = 0] \leq (1 + c\alpha)^{-1}
	\end{equation}
 	where
 	\begin{equation*}
 		V_T(\eta_T) = \frac{\tfrac{\varepsilon^2}{T} \int_0^T N_s(\eta)^2 \, \mathrm ds - \Big(\tfrac{\varepsilon}{T} \int_0^T N_s(\eta) \, \mathrm ds \Big)^2 + \tfrac{1}{T}N(\eta_T)}{ \tfrac{\varepsilon^2}{T} \int_0^T N_s(\eta)^2 \, \mathrm ds + \tfrac{1}{T}N(\eta_T)}
 	\end{equation*}
 	on the event $\{\eta_T \neq 0\}$ as all customers in $\eta$ have mark $\varepsilon>0$.
	Let $\eta_{\operatorname{st}}$ denote a stationary version of $\eta$ i.e.\ a Poisson point process with intensity measure 
	\begin{equation*}
		\varepsilon \alpha \1_{\{s < t \}} \1_{\{t-s \leq \varepsilon \}} \mathrm ds \mathrm dt \delta_\varepsilon(\mathrm du).
	\end{equation*}
	We have $N_0(\eta_{\operatorname{st}}) \sim \operatorname{Poi}(\gamma(\alpha))$ where
	\begin{equation*}
		\gamma(\alpha) \coloneqq	\varepsilon \alpha \int_{-\infty}^0 \mathrm ds \int_0^\infty \mathrm dt \, \1_{\{t-s \leq \varepsilon \}}  = \tfrac{1}{2} \alpha \varepsilon^3.
	\end{equation*}
	By the ergodic theorem for regenerative processes (see e.g.\ \cite[Ch.\ V, Theorem 3.1]{Asmussen.2003}), we hence have
	\begin{equation*}
		\lim_{T \to \infty} \frac{1}{T} \int_0^T N_s(\eta) \, \mathrm ds = \mathbb E[N_0(\eta_{\operatorname{st}})] = \gamma(\alpha)
	\end{equation*}
	as well as
	\begin{equation*}
		 \lim_{T \to \infty} \frac{1}{T} \int_0^T N_s(\eta)^2 \, \mathrm ds = \mathbb E[N_0(\eta_{\operatorname{st}})^2] = \gamma(\alpha)^2 + \gamma(\alpha)
	\end{equation*}
	almost surely. As in the proof of Proposition \ref{Proposition: Upper bound on effective mass}, the law of large numbers and the elementary renewal theorem yield $N(\eta_T)/T \to \beta(\alpha)$ almost surely. Hence
	\begin{equation*}
			\lim_{T\to \infty} \frac{\tfrac{\varepsilon^2}{T} \int_0^T N_s(\eta)^2 \, \mathrm ds - \Big(\tfrac{\varepsilon}{T} \int_0^T N_s(\eta) \, \mathrm ds \Big)^2 + \tfrac{1}{T}N(\eta_T)}{ \tfrac{\varepsilon^2}{T} \int_0^T N_s(\eta)^2 \, \mathrm ds + \tfrac{1}{T}N(\eta_T)} = \frac{ \varepsilon^2 \gamma(\alpha) + \beta(\alpha)}{ \varepsilon^2 \gamma(\alpha) + \varepsilon^2\gamma(\alpha)^2 + \beta(\alpha) }
	\end{equation*}
	almost surely. Using that $\lim_{T \to \infty}\mathbb P(\mathcal X_T(\eta)=0) >0$ yields, as in the proof of Proposition \ref{Proposition: Upper bound on effective mass}, with the dominated convergence theorem 
	\begin{equation*}
		 \lim_{T \to \infty}\mathbb E[V_T(\eta_T)|\mathcal X_T(\eta) = 0]  =\frac{ \varepsilon^2 \gamma(\alpha) + \beta(\alpha)}{  \varepsilon^2 \gamma(\alpha) + \varepsilon^2\gamma(\alpha)^2 + \beta(\alpha) }  
	\end{equation*}
	which in turn yields \eqref{Equation: upper bound that we need to show} and hence the statement. 
\end{proof}

\section{Strong-coupling estimates for non-regular polaron models}
\label{Section: Implications to non-regular polaron models}

For the remainder of the text, we assume that $\omega$ and $v$ satisfy \eqref{Assumption: Assumption 1} and \eqref{Equation: integrability Assumption}, whereas \eqref{Equation: Assumption regularity} might not hold. Let $\mu$ and $\nu(t, \cdot)$ denote the measures on $[0, \infty)$ such that
\begin{equation}
	\label{Equation: v and omega in terms of Laplace trafos}
	|v(k)|^2 = \int_{(0, \infty)} \mu(\mathrm du) \, e^{-u |k|^2/2}, \quad e^{-\omega(k)t} = \int_{[0, \infty)} \nu(t, \mathrm du) \, e^{- u |k|^2/2}
\end{equation}
for all $k\in \R^d\setminus \{0\}$ and $t\geq 0$ (see e.g. \cite{Schilling.Song.Vondracek.2012}) such that we have for the kernel $\tilde \kappa^+(t, \, \cdot \, ) \coloneqq \mu*\nu(t, \, \cdot \,)$ 
\begin{equation*}
	|v(k)|^2 e^{-\omega(k)t} = \int_{(0, \infty)} \tilde{\kappa}^+(t, \mathrm du) \, e^{-u|k|^2/2}.
\end{equation*}
Let $\kappa^+(t, \cdot)$ denote the unique measure such that for every non-negative measurable function $f$ on $(0, \infty)$
\begin{equation*}
	\int_{(0, \infty)}f(u) \, \kappa^+(t, \mathrm du) = \int_{(0, \infty)} (2\pi/u)^{d/2} f(u^{-1/2}) \, \tilde \kappa^+(t, \mathrm du)
\end{equation*}
i.e.\ $\kappa^+(t, \cdot)$ has Radon--Nikodym derivative $u \mapsto (2\pi)^{d/2} u^d$ with respect to the pushforward of $\tilde \kappa^+(t, \cdot)$ under the map $u\mapsto u^{-1/2}$. Provided that $v$ is square integrable, it is not difficult to show that $\kappa^+$ is defined exactly such that \eqref{Equation: Definition of w and kernel} holds. However, in general the first integral in \eqref{Equation: Definition of w and kernel} might fail to exist.
As for the regular case, there is a point process $\hatQ$ associated to $H_\alpha(0)$. Notice however, that the definition \eqref{Equation: Q hat in terms of Q+} does not make sense in the generality considered here, as the intensity measure of $\Qplus$ given in \eqref{Equation: intensity measure of Qplus} might have infinite mass. However, we might define $\hatQ$ as the unique measure on $\mathbf N_{\operatorname{f}}(\mathcal I)$ such that for every measurable function $f:\mathbf N_{\operatorname{f}}(\mathcal I) \to [0, \infty)$
\begin{equation*}
	\hatEQ[f] = \frac{1}{Z_{\alpha, T}}\sum_{n=0}^\infty \frac{\alpha^n}{n!} \int_{[0, T]^n \times [0, T]^n} \mathrm ds \mathrm dt \, \1_{\{s<t\}}  \int_{(0, \infty)^n} \bigotimes_{i=1}^n \kappa^+(t_i-s_i, \mathrm du_i) \phi\Big(\sum_{i=1}^n \delta_{(s_i, t_i, u_i)}\Big)  f\Big(\sum_{i=1}^n \delta_{(s_i, t_i, u_i)}\Big)
\end{equation*}
where $Z_{\alpha, T} = \langle \Omega, e^{-T H_\alpha(0)} \Omega \rangle$ acts as a normalization constant. If we define 
\begin{equation*}
	w(t, x) \coloneqq \int_{(0, \infty)} e^{-u^2 |x|^2/2}  \, \kappa^+(t, \mathrm du)
\end{equation*}
(notice that the first integral in \eqref{Equation: Definition of w and kernel} might now fail to exist) and the path measure $\hatP$ through \eqref{Equation: definition of path measure} then the Feynman--Kac formula \eqref{Equation: FK formula} and the duality between $\hatP$ and $\hatQ$ given in \eqref{Equation: path measure in terms of point process} and \eqref{Equation: point process as a mixture of PPP} remain true, compare to \cite[Theorem 2]{Pol26}.
Let us write
\begin{equation*}
	\rho_\alpha(0) \coloneqq \begin{cases}
		|\langle \Omega, \phi_\alpha \rangle|^2 \quad &\text{ if } H_\alpha(0) \text{ has a ground state } \phi_\alpha \\
		0 &\text{ else.}
	\end{cases}
\end{equation*}
We still have the representations
\begin{align}
	\label{Equation: spectral properties through point process1}
	\rho_\alpha(0) &= \lim_{T\to \infty} \hatQ(\mathcal X_{T/2} = 0) = \inf_{T>0} \hatQ(\mathcal X_{T/2} = 0) \nonumber \\
	E_\alpha &= \lim_{T\to \infty} \partial_{t} \widehat{\mathbf Q}_{\alpha, T}(\mathcal X_t = 0) \big|_{t=0} =  \inf_{T>0} \partial_{t} \widehat{\mathbf Q}_{\alpha, T}(\mathcal X_t = 0) \big|_{t=0} \nonumber \\
	m_{\operatorname{eff}}(\alpha) &\geq \Big(\liminf_{T\to \infty} \widehat{\mathbf E}_{\alpha, T}[\sigma^2_T/T] \Big)^{-1}
\end{align}
where the first and second lines follow as in the regular case (using \cite[Proposition 5]{Pol26} instead of Proposition \ref{Proposition: renewal transform polaron}) and where the last inequality was shown in \cite[Theorem 3]{Pol26}.
Provided that $\omega$ is massive, we additionally have
\begin{align}
	\label{Equation: spectral properties through point process2}
	m_{\operatorname{eff}}(\alpha) &= \Big(\lim_{T\to \infty} \widehat{\mathbf E}_{\alpha, T}[\sigma^2_T/T] \Big)^{-1} \nonumber \\
	\langle \phi_{\alpha}, \mathbf N \phi_\alpha \rangle &= \lim_{T\to \infty}  \frac{1}{T} \int_0^T \widehat{\mathbf E}_{\alpha, T}[N_s] \mathrm ds
\end{align}
where the first equality follows from \cite[Theorem 3]{Pol26} and the second equality follows as in the regular case.
In order to derive the bounds in Theorem \ref{Theorem: non regular polaron models}, we will regularize the Hamiltonian $H_\alpha(0)$ and then take the regularization parameter $\varepsilon$ to zero.
We fix some $\varepsilon_0>0$ such that $\mu([\varepsilon_0, \varepsilon_0^{-1}])>0$. Let $\varepsilon \in (0, \varepsilon_0)$.
We define $v_\varepsilon$ and $\omega_\varepsilon$ such that \eqref{Equation: v and omega in terms of Laplace trafos} holds after we replace $\mu$ by its restriction to $[\varepsilon, \varepsilon^{-1}]$ and $\nu$ by $\nu_{\varepsilon}(t, \mathrm du) \coloneqq e^{-\varepsilon t} \nu(t, \mathrm du)$, i.e.\
\begin{equation}
	\label{Equation: Normalization of Hamiltonian}
	|v_\varepsilon(k)|^2 = \int_{[\varepsilon, 1/\varepsilon]} \mu(\mathrm du) \, e^{-u |k|^2/2}, \quad \omega_\varepsilon(k) = \omega(k) + \varepsilon
\end{equation}
Notice that $v_\varepsilon, \omega_\varepsilon$ satisfy \eqref{Equation: Assumption regularity} as well as \eqref{Assumption: Assumption 1}.
We denote by $\kappa_\varepsilon^+$ the accordingly defined kernel and by $\widehat{\mathbf Q}_{\alpha, T}^\varepsilon, \mathbf Q_{\alpha, T}^{\pm, \varepsilon}$ the corresponding point processes. 
Using the monotone convergence theorem, one convinces oneself that for every non-negative measurable $f:\mathbf N_{\operatorname{f}}(\mathcal I) \to [0, \infty)$
\begin{equation}
	\label{Equation: Convergence of Qeps to Q}
	\hatEQ[f] = \lim_{\varepsilon \downarrow 0} \widehat{\mathbf E}_{\alpha, T}^\varepsilon[f].
\end{equation}

\begin{prop}
	\label{Propsoition: monotonicity in regularization parameter}
	We have for every $\varepsilon \in (0, \varepsilon_0)$
	\begin{equation*}
		\widehat{\mathbf Q}_{\alpha, T}^\varepsilon \preceq \widehat{\mathbf Q}_{\alpha, T}.
	\end{equation*}
\end{prop}

\begin{proof}
	Let $0< \varepsilon < \delta< \varepsilon_0$.
	Notice that $\kappa_\varepsilon^+(t, A) \geq \kappa_\delta^+(t, A)$ for every $t\geq 0$ and every $A\in \mathcal B((0, \infty))$. By the Radon--Nikodym theorem for kernels, 
	there hence exists some measurable function $f_{\varepsilon, \delta}:(0, \infty) \times (0, \infty) \to [0, 1]$ such that $f_{\varepsilon, \delta}(t, \cdot)$ is for every $t>0$ a Radon--Nikodym density of $\kappa_\delta^+(t, \cdot)$ with respect to  $\kappa_\varepsilon^+(t, \cdot)$. We then have
	\begin{equation*}
		 \widehat{\mathbf Q}_{\alpha, T}^\delta(\mathrm d\xi) \propto \phi(\xi) \mathbf Q_{\alpha, T}^{+, \delta}(\mathrm d\xi)  \propto \phi(\xi) \prod_{(s, t, u) \in \xi} f_{\varepsilon, \delta}(t-s, u) \mathbf Q_{\alpha, T}^{+, \varepsilon}(\mathrm d\xi).
	\end{equation*}
	Hence, if $\gamma^\varepsilon$ and $\gamma^\delta$ denote the Papangelou intensities of $\widehat{\mathbf Q}_{\alpha, T}^\varepsilon$ and $\widehat{\mathbf Q}_{\alpha, T}^\delta$ with respect to $\mathbf Q_{\alpha, T}^{+, \varepsilon}$ and if $\xi_1 \leq \xi_2$ then 
	\begin{equation*}
		\gamma^\delta(s, t, u, \xi_1) = f_{\varepsilon, \delta}(t-s, u) \mathbb E_{\xi_1}[e^{-u^2|X_{s, t}|^2/2} ]  \leq   \mathbb E_{\xi_1}[e^{-u^2|X_{s, t}|^2/2} ] \leq \mathbb E_{\xi_2}[e^{-u^2|X_{s, t}|^2/2} ] = \gamma^\varepsilon(s, t, u, \xi_2)  
	\end{equation*}
	by Lemma \ref{Lemma: Expected value of qc function decreasing in xi},
	such that we obtain with \cite[Theorem 1.1]{GK97}
	\begin{equation*}
		\widehat{\mathbf Q}_{\alpha, T}^\delta \preceq \widehat{\mathbf Q}_{\alpha, T}^\varepsilon.
	\end{equation*}
	The statement hence follows from \eqref{Equation: Convergence of Qeps to Q}.
\end{proof}

\begin{proof}[Proof of Theorem \ref{Theorem: non regular polaron models}]
	Let $\delta \in (0, 1)$ and $\varepsilon \in (0, \varepsilon_0)$. By Proposition \ref{Propsoition: monotonicity in regularization parameter} and Theorem \ref{Theorem: strong-coupling asymptotics of vacuum overlap} there exists some $\alpha_0>0$ such that for all $\alpha \geq \alpha_0$
	\begin{equation*}
		|\langle \Omega, \phi_\alpha \rangle|^2 = \lim_{T\to \infty} \hatQ(\mathcal X_{T/2} = 0) \leq \lim_{T\to \infty} \widehat{\mathbf Q}_{\alpha, T}^\varepsilon(\mathcal X_{T/2} = 0) \leq \exp\Big(-(1- \delta) \alpha \int_{\R^d} \frac{|v_\varepsilon(k)|^2}{\omega_\varepsilon(k)^2} \, \mathrm dk  \Big)
	\end{equation*}
	and hence
	\begin{equation*}
		\liminf_{\alpha \to \infty} \frac{-\log |\langle \Omega, \phi_\alpha \rangle|^2}{\alpha} \geq (1- \delta) \int_{\R^d} \frac{|v_\varepsilon(k)|^2}{\omega_\varepsilon(k)^2} \, \mathrm dk.
	\end{equation*}
	Taking $\delta, \varepsilon \downarrow 0$ yields with the monotone convergence theorem
		\begin{equation*}
		\liminf_{\alpha \to \infty} \frac{-\log |\langle \Omega, \phi_\alpha \rangle|^2}{\alpha} \geq \int_{\R^d} \frac{|v(k)|^2}{\omega(k)^2} \, \mathrm dk.
	\end{equation*}
	The rest of the statements can be shown in the same manner.
\end{proof}

\section{Absence of ground states for Nelson-type models}
\label{Section: Absence of GS}
It is well known that if $H_\alpha(P)$ has a ground state, then it is unique (up to a phase) and non-orthogonal to $\Omega$, see \cite{Miyao.2010} for a proof for the Fröhlich polaron that generalizes to our setup, see also \cite[Appendix A]{Pol26} for a sketch of the proof. Hence, if we set
\begin{equation*}
		\rho_\alpha(P) \coloneqq \begin{cases}
			|\langle \Omega, \phi_{\alpha, P} \rangle|^2  &\text{ if }H_\alpha(P) \text{ has a ground state } \phi_{\alpha, P} \\
			0  &\text{ else }
		\end{cases}
\end{equation*}
then $H_{\alpha}(P)$ has a ground state if and only if $\rho_\alpha(P)>0$.
In order to prove Theorem \ref{Theorem: Criterion for absence of ground states}, it therefore suffices to show that $\rho_\alpha(P) = 0$ for all $P\in \R^d$ under the given assumptions. For this, we will once again express $\rho_\alpha(P)$ in terms of $\hatQ$. We define the measure $\widehat{\mathbf Q}_{\alpha, T, P}$ by
\begin{equation*}
	\widehat{\mathbf Q}_{\alpha, T, P}(\mathrm d\xi) \propto e^{-|P|^2 \sigma_T^2(\xi)/2} \hatQ(\mathrm d\xi).
\end{equation*}

\begin{prop}
	\label{Proposition: Vacuum overlap of H(P) in terms of hatQ}
	We have 
	\begin{equation*}
		\rho_\alpha(P) = \lim_{T\to \infty} \widehat{\mathbf Q}_{\alpha, T, P}(\mathcal X_{T/2} = 0) = \inf_{T>0} \widehat{\mathbf Q}_{\alpha, T, P}(\mathcal X_{T/2} = 0). 
	\end{equation*}
\end{prop}
\begin{proof}
	Let $\nu_{\alpha, P}$ denote the spectral measure of $H_{\alpha}(P)$ with respect to $\Omega$. We then have\footnote{Under the additional assumption \eqref{Equation: Assumption regularity}, the statement can be shown similarly to Proposition \ref{Proposition: renewal transform polaron}.} \cite[Proposition 5]{Pol26}
	\begin{equation*}
		\mathbf R_T[\nu_{\alpha, P}] = \widehat{\mathbf Q}_{\alpha, T, P} \circ \mathcal X_{|T}^{-1}.
	\end{equation*}
	By a well-known application of Perron--Frobenius theory (see e.g.\ \cite[Appendix A]{Pol26}) we have $E_\alpha(P) = \inf \operatorname{supp}(\nu_{\alpha, P})$
	such that the statement follows as in the proof of Proposition \ref{Proposition: GSE in terms of point process}.
\end{proof}

As in Section \ref{Section: Implications to non-regular polaron models}, we regularize the Hamiltonian by \eqref{Equation: Normalization of Hamiltonian} and define the
kernels $\kappa^\pm_\varepsilon$ and the point processes $\widehat{\mathbf Q}_{\alpha, T}^\varepsilon, \mathbf Q_{\alpha, T}^{\pm, \varepsilon}$ accordingly. 

\begin{prop}
	\label{Proposition: Lower bound on Q_P}
	For every $P\in \R^d$ and $\varepsilon \in (0, \varepsilon_0)$
	\begin{equation*}
		\widehat{\mathbf Q}_{\alpha, T, P}^\varepsilon \succeq \mathbf Q_{\alpha, T}^{-, \varepsilon}.
	\end{equation*}
\end{prop}

\begin{proof}
	We proceed similarly to the proof of Proposition \ref{Propostion: First bounds on Qhat}.
	The Papangelou intensity of $\widehat{\mathbf Q}_{\alpha, T, P}^\varepsilon$ with respect to $\mathbf Q_{\alpha, T}^{-, \varepsilon}$ is given by
	\begin{equation*}
		(s, t, u, \xi) \mapsto \frac{\exp\big(- \tfrac{1}{2}|P|^2 \sigma_T^2(\xi + \delta_{(s, t, u)})\big)}{\exp\big(- \tfrac{1}{2}|P|^2 \sigma_T^2(\xi) \big)} \cdot \frac{ \phi( \xi + \delta_{(s, t, u)})}{\phi(\xi)} \cdot \big(1 + u^2|t-s| \big)^{d/2}
	\end{equation*}
	and hence, as a consequence of \eqref{Equation: FGC} and Lemma \ref{Lemma: sigma2 decreasing}, bounded below by 1. The statement hence follows from  \cite[Theorem 1.1]{GK97}.
\end{proof}

\begin{proof}[Proof of Theorem \ref{Theorem: Criterion for absence of ground states}]
	Using Proposition \ref{Proposition: Lower bound on Q_P}, we have for every $P\in \R^d$,  $T>0$
	\begin{equation}
		\label{Equation: Upper bound on the vacuum overlap for general P}
		\rho_\alpha(P) \leq \widehat{\mathbf Q}_{\alpha, T, P}(\mathcal X_{T/2} = 0) = \lim_{\varepsilon \downarrow 0}  \widehat{\mathbf Q}_{\alpha, T, P}^\varepsilon(\mathcal X_{T/2} = 0) \leq \lim_{\varepsilon \downarrow 0}  \mathbf Q_{\alpha, T}^{-, \varepsilon}(\mathcal X_{T/2} = 0).
	\end{equation}
	If we define
	\begin{equation*}
		g_\varepsilon^-(t) \coloneqq \kappa_\varepsilon^-(t, (0, \infty))
	\end{equation*}
	for $t\geq0$, we have
	\begin{equation}
		\label{Equation: upper bound on dormant probability for Q-eps}
		\mathbf Q_{\alpha, T}^{-, \varepsilon}(\mathcal X_{T/2} = 0) \leq \exp\Big( - \alpha \int_0^{T/2} t \, g_\varepsilon^-(t) \, \mathrm dt  \Big),
	\end{equation}
	recall \eqref{Equation: integral over w}. As $g_\varepsilon^- \geq g_\delta^-$ for all $0 < \varepsilon < \delta$, we have by the monotone convergence theorem, 
	\begin{equation*}
	 	 \lim_{T \to \infty} \lim_{\varepsilon \downarrow 0} \int_0^{T/2} t \, g_\varepsilon^-(t) \, \mathrm dt = \lim_{\varepsilon \downarrow 0} \lim_{T \to \infty} \int_0^{T/2} t \, g_\varepsilon^-(t) \, \mathrm dt = \lim_{\varepsilon \downarrow 0}  \int_{\R^d} \frac{|v_\varepsilon(k)|^2}{(\omega_\varepsilon(k) + |k|^2/2)^2} \, \mathrm dk = \infty
	\end{equation*}
	such that \eqref{Equation: Upper bound on the vacuum overlap for general P} and \eqref{Equation: upper bound on dormant probability for Q-eps} yield $\rho_\alpha(P) = 0$ and hence the statement.
\end{proof}

\end{document}